\pdfoutput=1
\documentclass[aps,prx,twocolumn,superscriptaddress,10pt]{revtex4-2}
\usepackage{amsmath}
\usepackage{amssymb}
\usepackage{graphicx}

\usepackage[colorlinks=true]{hyperref}
\usepackage{physics}
\usepackage{mathrsfs}
\usepackage{comment}

\renewcommand\({\begin{equation}}	
\renewcommand\){\end{equation}}
\renewcommand\[{\begin{eqnarray}}	
\renewcommand\]{\end{eqnarray}}

\DeclareFontFamily{OT1}{pzc}{}
\DeclareFontShape{OT1}{pzc}{m}{it}{ <-> s*[1.26] pzcmi7t }{}
\DeclareMathAlphabet{\mathpzc}{OT1}{pzc}{m}{it}

\usepackage[dvipsnames]{xcolor}
\definecolor{VortexInk}{HTML}{173F54}
\hypersetup{linkcolor=VortexInk,citecolor=VortexInk,urlcolor=VortexInk}
\makeatletter
\newcommand{\referencesintoc}{%
  \renewcommand{\l@f@section}{\addvspace{.7em}\bfseries
    \leftskip\z@\parindent\z@\let\numberline\@gobble}%
}
\newcommand{\manuscriptcontents}{%
  \begingroup
  \small\hypersetup{linkcolor=black}%
  \renewcommand{\l@f@section}{\addvspace{.70em}}%
  \renewcommand{\appendix@toc}{%
    \par\vfil\penalty-10000 
    \noindent\textbf{Appendices}\par\nobreak
    \vspace{.3em}%
    \renewcommand{\l@f@section}{\addvspace{.10em}}%
  }%
  \tableofcontents
  \endgroup
}
\makeatother

\begin{document}

\title{Dual electrodynamics of altermagnetic vortices}
\author{Ji Zou}
\email{Contact author: ji.zou@kfupm.edu.sa}
\affiliation{Physics Department, King Fahd University of Petroleum and Minerals, 31261, Dhahran, Saudi Arabia}
\affiliation{Quantum Center, KFUPM, Dhahran, Saudi Arabia}

\begin{abstract}
We develop a nonlinear dual electrodynamics of vortices in a two-dimensional easy-plane $d$-wave altermagnet. We show that a stationary vortex maps onto an electric charge with an attached quadrupole of magnetic flux.
The winding number of the N\'eel vector determines the dual electric charge, while the out-of-plane component of the net spin plays the role of the dual magnetic flux. The associated spin current maps onto the electric field, and the gapless spin wave plays the role of the photon. 
Importantly, we find that the altermagnetic character of the system manifests itself in the nonlinear constitutive relations of the dual medium through a magnetoelectric coupling. The equilibrium spin current associated with a vortex allows this nonlinear coupling between the net and staggered spins to manifest itself already in linear response. An applied magnetic field perpendicular to the easy plane induces a quadrupolar tilt of the N\'eel vector that decays as $1/r^2$ with distance $r$ from the vortex core. In contrast, for a slowly translating vortex, the motion-induced tilt reverses sign upon reversing the velocity, decaying as $1/r^3$. 
Finally, we show that an oscillating vortex-antivortex pair radiates acoustic spin waves in which the net and staggered spins oscillate in phase along one crystal diagonal and out of phase by $\pi$ along the other.
\end{abstract}

\date{\today}
\maketitle

\section{Introduction}
\label{sec:introduction}

Altermagnets have emerged as a distinct class of collinear magnets, which combine a vanishing net magnetization with a lifting of spin degeneracy that does not rely on spin-orbit coupling~\cite{sym,land,bands,Octupoles}. Their two magnetic sublattices are related by a crystal rotation rather than by a translation or an inversion~\cite{SpinSpace,Takahashi}, so that the exchange interactions on the two sublattices differ along a given crystal direction. In momentum space, this exchange inequivalence splits magnons of opposite spin by an amount that changes sign under the rotation~\cite{theorymagnon,magnon,Switch}. In real space, it allows a nonuniform N\'eel order to induce a local magnetization~\cite{Yershov}, as has been explored for domain walls~\cite{Gomonay,Kravchuk}, skyrmions~\cite{jin,liu}, and the transport of electrons through textures~\cite{vak,schrade,maiani}. A magnetic texture in an altermagnet thus carries information about the underlying exchange that its antiferromagnetic counterpart lacks.

\begin{figure*}[t]
\centering
\includegraphics[width=0.96\textwidth]{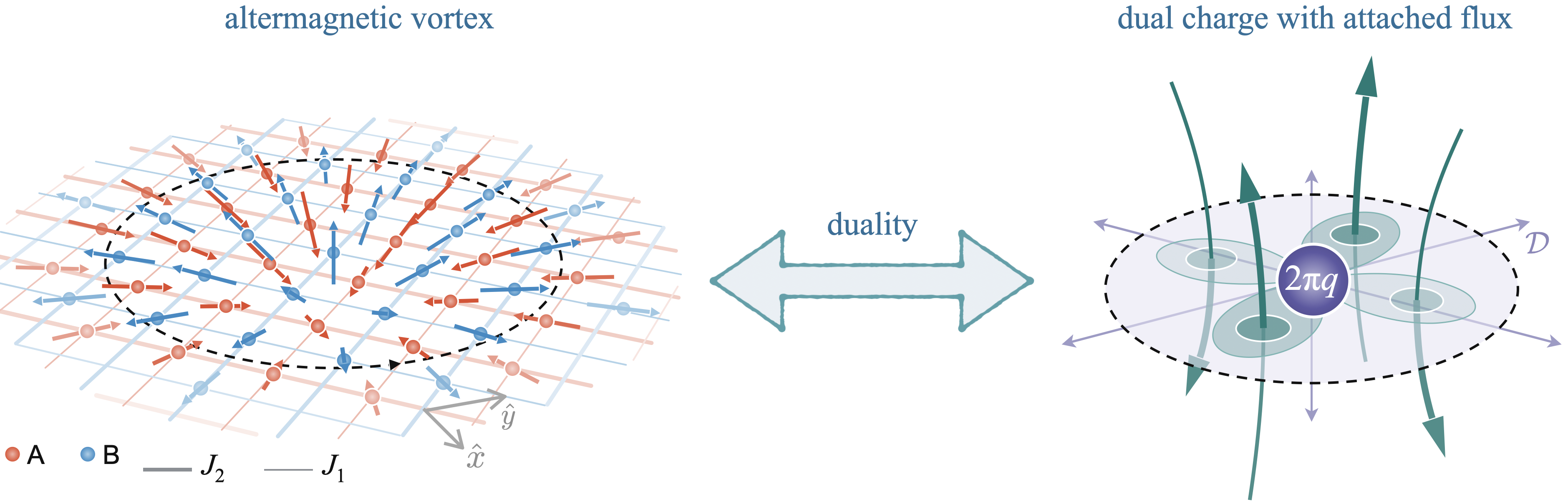}
\caption{An altermagnetic vortex and its dual description. \textit{Left.} Spins on sublattices $A$ (red) and $B$ (blue) form a vortex of winding $q=+1$ and core polarity $p=+1$. The stronger bonds $J_2$ (thick lines) lie along $\hat{\mathbf x}+\hat{\mathbf y}$ on $A$ and $\hat{\mathbf x}-\hat{\mathbf y}$ on $B$. \textit{Right.} The winding of the N\'eel order along the dashed contour gives the outward flux $2\pi q$ of the dual electric displacement $\mathbf D$. The teal arrows indicate the dual magnetic induction $b=cs_z$. For a symmetric vortex at zero field, adjacent lobes carry equal and opposite fluxes, giving zero total dual magnetic flux.}
\label{fig:duality}
\end{figure*}

Among such textures, vortices are of particular interest~\cite{shinjo,Chern,kom,zdot}, which are ubiquitous in nature and play a central role in the equilibrium and transport properties of a wide range of systems, from superfluids and superconductors to conventional ferromagnets and antiferromagnets (AFMs). Consider the vortex shown in the left panel of Fig.~\ref{fig:duality}. The N\'eel order twists along the tangent to the dashed circle, so that, upon encircling the core, one samples every direction of the twist relative to the crystal axes. A single vortex thus probes the entire angular structure of the exchange anisotropy at once. Furthermore, the twist is protected by topology and persists in equilibrium. It sustains a circulating spin current~\cite{KimChung} and gives rise to the logarithmic interaction underlying the Berezinskii-Kosterlitz-Thouless (BKT) transition~\cite{ber,KT,Troncoso}, while the motion of vortices transports winding through the film~\cite{zv,zc,ze, tserkovnyak2019quantum}. The recent imaging of vortex-antivortex pairs in MnTe~\cite{amin} and of merons in hematite~\cite{TanHematite,fe} shows that such textures can be resolved in compensated magnets.

These properties raise an intriguing question: what distinguishes a vortex in an altermagnet from its counterpart in an ordinary AFM? Since the twist samples all crystal directions, one might expect a pronounced difference. The answer, however, is not obvious. The defining property of a vortex, its winding number, does not distinguish the two sublattices. As a result, an altermagnet and an AFM of equal spin stiffness support vortices with identical windings and the same logarithmic interaction. Where, then, does the altermagnetic character of a vortex reside?

In this work, we address this question by developing a nonlinear dual electrodynamics of vortices in a two-dimensional easy-plane $d$-wave altermagnet. Our starting point is the duality between a compact phase and a gauge field in $(2+1)$ dimensions~\cite{Peskin,DH,FL,DualKT}, which has been applied to vortices in superfluids~\cite{Arovas,Moroz,shinn} and easy-plane ferromagnets~\cite{Dasgupta}. The resulting dictionary is simple and appealing. The winding of the N\'eel vector becomes an electric charge, the out-of-plane component of the net spin a magnetic flux, the spin current an electric field, and the gapless spin wave a photon. Spin conservation takes the form of Faraday's law, while conservation of winding translates into charge conservation. This language separates what is fixed by topology from what depends on the magnet. In both the altermagnet and the AFM, the winding fixes the charge of a vortex, and the two magnets differ only in the medium in which this charge is embedded. For the AFM, this medium is linear and isotropic at long wavelengths. For the altermagnet, the exchange inequivalence enters the constitutive relations and endows the medium with a nonlinear magnetoelectric coupling. The altermagnetic character of a vortex thus resides in the medium rather than in the charge.

The influence of the medium is visible already for a vortex at rest. As illustrated in Fig.~\ref{fig:duality}, an altermagnetic vortex maps onto an electric charge with an attached quadrupole of magnetic flux. The flux originates from the local canting of the two sublattices, which occurs even in the absence of an applied field and produces a spin density along the hard axis. The sign of the quadrupole reverses with the core polarity and with the exchange difference between the two sublattices. Away from the core, however, the gauge field alone does not reveal the sign of the exchange difference. The dual medium possesses a further dynamical variable, the tilt of the N\'eel vector out of the easy plane. Upon eliminating this tilt about a uniform in-plane state, we obtain a quadratic gauge action that is even in the exchange difference. The sign survives only in the induced tilt.

How can this sign be revealed? The gauge field drives the tilt through two couplings. The first is a linear mixing of the two bulk spin-wave modes, which is present for any spin wave propagating away from the crystal axes. The second is the magnetoelectric coupling, which is of fourth order in fluctuations about uniform order and is therefore absent from the linear response of a uniform altermagnet. However, a vortex changes this situation qualitatively. Its equilibrium spin current plays the role of a static electric field, which the charge carries with it. In this background, the fourth-order coupling becomes bilinear in the net and staggered spins and manifests itself already in linear response. The vortex is thus at once the source of the dual field and the agent that exposes a nonlinear coupling of the medium.

Three situations, which we treat analytically, disentangle the two couplings. An applied magnetic field along the hard axis isolates the magnetoelectric coupling. It induces a quadrupolar tilt of the N\'eel vector that decays as $1/r^2$ with the distance $r$ from the core. The acoustic spin waves radiated by an oscillating vortex-antivortex pair, in contrast, isolate the linear mixing. In these waves, the net and staggered spins oscillate in phase along one crystal diagonal and out of phase along the other. For a slowly translating vortex, finally, both couplings contribute at the same order to the tilt odd under velocity reversal, which decays as $1/r^3$, and their relative weights determine its angular dependence. In the leading exchange theory, the first and third angular harmonics appear with a fixed amplitude ratio, and the first harmonic arises entirely from the magnetoelectric coupling. Interestingly, this harmonic would be missed upon linearizing the spin action about uniform order, and its weight can distinguish two altermagnets with identical long-wavelength magnon dispersions. A vortex thus gives access to couplings of the altermagnet that leave its linear spin waves unchanged.

The remainder of the paper is organized as follows.
In Sec.~\ref{sec:model}, we derive the effective spin
action from a microscopic exchange model and identify
the conservation laws associated with spin and winding.
In Sec.~\ref{sec:duality}, we develop the dual
electrodynamics of vortices, derive Maxwell's equations
and the constitutive relations of the dual medium,
and discuss its elementary excitations. We also obtain
the force exerted by the dual electromagnetic fields
on a vortex.

In Sec.~\ref{sec:statics}, we study the spin density
and circulating spin current around a stationary vortex.
We then derive the interaction between vortices and
examine the consequences of its anisotropy for the BKT
transition. In Sec.~\ref{sec:medium}, we explore the
nonlinear magnetoelectric response of the dual medium
to an applied magnetic field and to vortex motion.
In Sec.~\ref{sec:dynamics}, we calculate the inertia
of a vortex and the power and polarization of the
spin waves radiated by an oscillating vortex-antivortex
pair. We conclude in Sec.~\ref{sec:discussion}.

\section{Effective field theory of easy-plane altermagnets}
\label{sec:model}

\subsection{Microscopic model and continuum limit}
\label{sec:hamiltonian}

We consider an easy-plane magnet on the checkerboard lattice shown in the left panel of Fig.~\ref{fig:duality}. We take the film to be infinite in the $xy$ plane and assume continuous spin rotation symmetry about the hard axis $\hat{\mathbf z}$. The nearest-neighbor exchange $J>0$ favors antiparallel alignment of the spins on sublattices $A$ and $B$. Within each sublattice, the spins are coupled ferromagnetically along the diagonals $\boldsymbol\delta_\pm=a(\hat{\mathbf x}\pm\hat{\mathbf y})$, where $a$ is the lattice spacing. For spins of length $S$, we write the exchange Hamiltonian as
\begin{gather}
 \mathcal H_{\rm ex}
 =J\sum_{\langle ij\rangle}\mathbf S_i\cdot\mathbf S_j
 -\sum_{i,\boldsymbol\delta}
 J_{i,\boldsymbol\delta}\,\mathbf S_i\cdot\mathbf S_{i+\boldsymbol\delta},
 \label{eq:ham}\\
 \text{where}\;\;\; \begin{pmatrix}J_{A,+}&J_{A,-}\\
 J_{B,+}&J_{B,-}\end{pmatrix}
 =\begin{pmatrix}J_2&J_1\\J_1&J_2\end{pmatrix}.
 \label{eq:bonds}
\end{gather}
Here $\boldsymbol\delta$ runs over $\boldsymbol\delta_\pm$,
with each bond counted once. A spatial rotation by $\pi/2$
about a plaquette center interchanges the two sublattices
as well as the two diagonals, leaving Eq.~\eqref{eq:ham}
invariant. In the collinear ground state, however, this
lattice rotation interchanges the oppositely oriented
spins and thus reverses the N\'eel vector. The magnetic
order thus is invariant under the combined operation of this
lattice rotation and time reversal.
 We denote the average and half difference of the two ferromagnetic couplings $J_1,J_2>0$ by $\bar J=(J_1+J_2)/2$ and $\Delta=(J_2-J_1)/2$, respectively. We keep the sublattice labels and crystal axes fixed upon reversing $\Delta$. Setting $\Delta=0$ at fixed $J$ and $\bar J$ gives the reference AFM.

To see how the difference between $J_1$ and $J_2$ enters the continuum theory, consider a twist of the spins along $\boldsymbol\delta_+$. For $J_2>J_1$, the twist costs more energy on sublattice $A$ than on $B$. Along $\boldsymbol\delta_-$ the reverse holds. If the sublattice spins remain locally antiparallel, they rotate through the same angle along a given bond direction. The two contributions then add up to a term proportional to $J_1+J_2$ along either diagonal. To retain the effect of $\Delta$, we thus allow for a relative canting of the spins.

We introduce spin coherent states with $\mathbf n_i=\langle\mathbf S_i\rangle/S$. The exchange model assigns to each spin history a real-time weight $e^{i\mathcal S/\hbar}$, with
\begin{equation}
 \mathcal S=\sum_{i\in A}\mathcal S_B[\mathbf n_i]
           +\sum_{i\in B}\mathcal S_B[\mathbf n_i]
           -\int dt\,\langle\mathcal H_{\rm ex}\rangle .
 \label{eq:spin-path}
\end{equation}
In a gauge regular at the north pole, the Berry action of a spin with polar and azimuthal angles $(\theta_i,\phi_i)$ is $\mathcal S_B[\mathbf n_i]=\hbar S\int dt\,(\cos\theta_i-1)\dot\phi_i$.

For a texture smooth on the scale of $a$, we interpolate the two sublattice fields to the same position $\mathbf r$. We choose the unit N\'eel vector $\mathbf m$ along $\mathbf n_B-\mathbf n_A$ and parametrize the canting by $a^2\boldsymbol\ell=(\mathbf n_A+\mathbf n_B)/2$. The fixed spin lengths imply
\begin{equation}
 \mathbf n_{A,B}=a^2\boldsymbol\ell
     \mp\sqrt{1-a^4\boldsymbol\ell^2}\,\mathbf m,\quad
 \mathbf m^2=1,\quad\mathbf m\cdot\boldsymbol\ell=0 .
 \label{eq:canting}
\end{equation}
The upper sign refers to $A$. A magnetic unit cell of area $2a^2$ contains one spin of each sublattice. The net spin angular momentum per unit area is therefore $\mathbf s=\hbar S\boldsymbol\ell$. We assume a stable collinear state and expand in small canting and gradients, $a^4\boldsymbol\ell^2\ll1$ and $ka\ll1$, where $k$ is a characteristic wave number.

In the absence of canting, the two spins trace antipodal paths on the unit sphere. Their Berry terms add up to a total time derivative $-2\hbar S\dot\phi$ in the above gauge, where $\phi$ is the azimuthal angle of $\mathbf m$. For closed paths the solid angles cancel modulo $4\pi$, giving a unit phase factor since $2S$ is an integer. To first order in the canting we use the variation at fixed endpoints,
\begin{equation}
 \delta\mathcal S_B=\hbar S\int dt\,\delta\mathbf n_i\cdot
       (\mathbf n_i\times\dot{\mathbf n}_i).
 \label{eq:berry-variation}
\end{equation}
Both spins acquire the same increment $a^2\boldsymbol\ell$, and $\mathbf n_i\times\dot{\mathbf n}_i$ is unchanged upon reversing $\mathbf n_i$. The two variations thus add. Dividing by the unit cell area, we obtain
\begin{equation}
 \mathcal L_B=\mathbf s\cdot(\mathbf m\times\dot{\mathbf m}).
 \label{eq:berry}
\end{equation}
The net spin is conjugate to rotations of the staggered order~\cite{OTField}. This derivation applies to the smooth bulk, including smooth vortex cores of fixed polarity. 

To evaluate the exchange energy, we expand about the midpoint of each nearest-neighbor bond. Summing over $\mathbf d=\pm a\hat{\mathbf x},\pm a\hat{\mathbf y}$ from each $A$ site gives, up to a constant,
\begin{align}
 \mathcal E_J&=\frac{JS^2}{4a^2}\sum_{\mathbf d}
   \big[2a^2\boldsymbol\ell+(\mathbf d\cdot\nabla)\mathbf m\big]^2\notag\\
 &=4JS^2a^2\boldsymbol\ell^2+\frac{JS^2}{2}(\nabla\mathbf m)^2 .
 \label{eq:nearest}
\end{align}
The cross term cancels between opposite bonds. The two remaining terms give the costs of a uniform canting and a twist of the staggered order, respectively.

For the diagonal bonds we introduce $\partial_\pm=(\partial_x\pm\partial_y)/\sqrt{2}$. To linear order in $\boldsymbol\ell$, Eq.~\eqref{eq:canting} gives, for $\gamma=\pm$,
\begin{align}
 (\partial_\gamma\mathbf n_{A,B})^2
 &\simeq(\partial_\gamma\mathbf m)^2
 \mp 2a^2\partial_\gamma\mathbf m\cdot\partial_\gamma\boldsymbol\ell .
\end{align}
The cross term now changes sign between sublattices. Weighting each bond by its exchange coupling in Eq.~\eqref{eq:bonds} and using the bond length $\sqrt{2}a$, we obtain
\(\begin{aligned}
 \mathcal E_d={}&\frac{S^2}{2}\sum_{\gamma=\pm}
 \left[J_{A,\gamma}(\partial_\gamma\mathbf n_A)^2+
       J_{B,\gamma}(\partial_\gamma\mathbf n_B)^2\right]\\
 ={}&S^2\bar J(\nabla\mathbf m)^2 \!+\! 2a^2S^2\Delta
  \big(\partial_-\mathbf m\cdot\partial_-\boldsymbol\ell \! -\! \partial_+\mathbf m\cdot\partial_+\boldsymbol\ell\big).
 \label{eq:diagonal}
\end{aligned}\)
Integration by parts and the identity $\partial_+^2-\partial_-^2=2\partial_{xy}$, with $\partial_{xy}=\partial_x\partial_y$, then yield
\begin{align}
 \int d^2r\,\mathcal E_d
 &= S^2\int d^2r\,\big[\bar J(\nabla\mathbf m)^2
       +4a^2\Delta\,\boldsymbol\ell\cdot\partial_{xy}\mathbf m\big].
 \label{eq:diagonal-bulk}
\end{align}
We note that the average exchange contributes to the spin stiffness, while the term proportional to $\Delta$ couples the net spin to the difference between the curvatures of the N\'eel order along the two diagonals~\cite{Gomonay,Yershov}. 

We add the easy-plane anisotropy and Zeeman energies per unit area, $Km_z^2/2-hs_z$. Here $K>0$ is a phenomenological anisotropy constant and $h$ is the signed field in frequency units. Combining Eqs.~\eqref{eq:berry}, \eqref{eq:nearest}, and \eqref{eq:diagonal-bulk}, we obtain the Lagrangian density
\begin{equation}
 \begin{aligned}
 \mathcal L_0={}&\mathbf s\cdot
  \big(\mathbf m\times\dot{\mathbf m}-\lambda\partial_{xy}\mathbf m+h\hat{\mathbf z}\big)\\
 &-\frac{\mathbf s^2}{2\chi}-\frac{\rho_s}{2}(\nabla\mathbf m)^2-\frac K2m_z^2 ,
 \end{aligned}
 \label{eq:before}
\end{equation}
where the transverse spin susceptibility, stiffness, and altermagnetic coupling are, respectively,
\begin{equation}
 \chi=\frac{\hbar^2}{8Ja^2},\quad
 \rho_s=S^2(J+2\bar J),\quad
 \lambda=\frac{4a^2S\Delta}{\hbar}.
 \label{eq:parameters}
\end{equation}
In Eq.~\eqref{eq:before}, the curvature of the texture and the applied field couple to the same spin density. A stationary vortex can therefore carry a local spin density even at $h=0$.

\subsection{Effective spin action and symmetries}
\label{sec:lagrangian}

The Lagrangian is quadratic in the net spin density. We can therefore obtain an effective action for the staggered order by integrating over the two components of the net spin in the plane perpendicular to $\mathbf m$. The continuum path integral reads
\begin{equation}
 Z\propto\int\mathcal D\mathbf m\,\mathcal D\mathbf s\,
 \delta(\mathbf m^2-1)\delta(\mathbf m\cdot\mathbf s)\,
 e^{\frac{i}{\hbar}\int dt\,d^2r\,\mathcal L_0}.
 \label{eq:spin-integral}
\end{equation}
Projecting the coefficient of $\mathbf s$ in Eq.~\eqref{eq:before} onto this plane gives the stationary spin density $\mathbf s_*=\hbar S\boldsymbol\ell_*$,
\begin{equation}
 \mathbf s_*=\chi\big[\mathbf m\times\dot{\mathbf m}
 +(\mathsf I-\mathbf m\mathbf m^{\mathsf T})
 (h\hat{\mathbf z}-\lambda\partial_{xy}\mathbf m)\big].
 \label{eq:spin-saddle}
\end{equation}
Here $\mathsf I-\mathbf m\mathbf m^{\mathsf T}$ projects
onto the plane perpendicular to the N\'eel vector,
ensuring that the net spin density satisfies the constraint
$\mathbf m\cdot\mathbf s_*=0$.
We can write $\mathbf s_*=\chi\mathbf m\times D_t\mathbf m$ by introducing
\begin{equation}
 D_t\mathbf m=\dot{\mathbf m}+
 \mathbf m\times\big(\lambda\partial_{xy}\mathbf m-h\hat{\mathbf z}\big).
 \label{eq:covariant}
\end{equation}
Since $D_t\mathbf m$ is perpendicular to $\mathbf m$, the terms involving the net spin in Eq.~\eqref{eq:before} become
\begin{equation}
 -\frac{(\mathbf s-\mathbf s_*)^2}{2\chi}
 +\frac{\chi}{2}(D_t\mathbf m)^2 .
\end{equation}
The Gaussian integral gives a field-independent normalization. We thus obtain the effective action $\mathcal S_{\rm eff}=\int dt\,d^2r\,\mathcal L$, with
\begin{equation}
 \mathcal L=\frac{\chi}{2}(D_t\mathbf m)^2
 -\frac{\rho_s}{2}(\nabla\mathbf m)^2-\frac K2m_z^2.
 \label{eq:lagrangian}
\end{equation}
The applied field shifts the azimuthal angular velocity from $\dot\phi$ to $\dot\phi+h$. The mixed derivative $\partial_{xy}$ changes sign under a spatial rotation by $\pi/2$. This angular dependence reflects the interchange of the strong and weak diagonal bonds on a given sublattice.

At zero field, the term linear in $\lambda$ in Eq.~\eqref{eq:lagrangian} reads
\begin{equation}
 \mathcal L_{\rm a}^{(1)}
 =\chi\lambda\,\dot{\mathbf m}\cdot
        (\mathbf m\times\partial_{xy}\mathbf m).
 \label{eq:invariant}
\end{equation}
For $d_{xy}$ exchange this is the leading bulk coupling with one time derivative and two spatial derivatives, assuming spin-rotation-invariant derivative terms and confining the anisotropy to $K$. Indeed, the spatial integral of $\dot{\mathbf m}\cdot\partial_{xy}\mathbf m$ is a total time derivative up to a surface term. The product $\dot{\mathbf m}\cdot(\partial_x\mathbf m\times\partial_y\mathbf m)$ vanishes since all three derivatives lie in the tangent plane of the unit sphere. Terms with derivatives acting on $\dot{\mathbf m}$ reduce to these contractions and Eq.~\eqref{eq:invariant} by integration by parts.

We denote the spin-wave velocity by $c=\sqrt{\rho_s/\chi}$ and the gap in frequency units by $\Omega=\sqrt{K/\chi}$. In the spin-rotation-invariant limit $K=h=0$, the two circularly polarized spin waves have frequencies
\begin{equation}
 \omega_\sigma=ck+\sigma\lambda k_xk_y,\qquad \sigma=\pm1,
 \label{eq:chiral}
\end{equation}
as derived in Sec.~\ref{sec:gauge-action}. Thus the same coefficient $\lambda$ that determines the signed magnon splitting~\cite{Gomonay} relates the net spin of a static texture to its curvature in Eq.~\eqref{eq:spin-saddle}. For the study of vortices, we retain a finite easy-plane
anisotropy $K>0$, such that the ground-state manifold is
$S^1$ and supports vortices with integer winding.

The twist varies most rapidly near the vortex core. We therefore examine the validity of the continuum theory on the scale of the core. The expansion in canting requires that $\omega$, $h$, and $\lambda k^2$ be small in magnitude compared with $8JS/\hbar$. We assume a vortex core size $\xi=c/\Omega$ much larger than $a$. The ratio of the frequency scales $\lambda/\xi^2$ and $c/\xi$ at the core is
\begin{equation}
 \epsilon_{\rm a}\equiv\frac{\lambda}{c\xi}
 =\frac{\sqrt{2}\,a\Delta}{\xi\sqrt{J(J+2\bar J)}},
\end{equation}
where the sign of $\epsilon_{\rm a}$ is fixed by the choice of sublattices and crystal axes. Outside the core the twist varies on the scale $r$, and the corresponding ratio falls off as $\epsilon_{\rm a}\xi/r$. The duality requires no expansion in $\epsilon_{\rm a}$. We use $\epsilon_{\rm a}^2\ll1$ in Sec.~\ref{sec:statics} to expand the vortex profile about its AFM limit.

For a stationary vortex at zero field,
Eq.~\eqref{eq:spin-saddle} relates the local spin
density to the spatial variation of the N\'eel order.
To calculate the spin density explicitly, we need
to determine the vortex profile. Some of its properties,
however, follow directly from the symmetries of the
action and require no expansion in $\epsilon_{\rm a}$.

Let us consider, for instance, the vortex shown in
Fig.~\ref{fig:duality}. We can reverse either the
direction of the N\'eel vector at the core or the
sense in which it winds around the core. To determine
how the out-of-plane spin density $s_z$ responds to
these two operations, we introduce the spin reflections
$\mathsf P$ and $\mathsf C$ listed in
Table~\ref{tab:symmetry}. The reflection $\mathsf P$
reverses $m_z$ and hence the core polarity $p$,
leaving the winding number $q$ unchanged. The
reflection $\mathsf C$ takes the azimuthal angle
$\phi$ to $-\phi$ and thus reverses the winding
at fixed polarity.

For either reflection $R$, we have $\det R=-1$, so that
\begin{equation}
    (R\mathbf m)\times(R\mathbf u)
    =-R(\mathbf m\times\mathbf u)
    \label{eq:reflection}
\end{equation}
for any spin-space vector $\mathbf u$. It follows from
Eqs.~\eqref{eq:spin-saddle} and \eqref{eq:covariant}
that $D_t\mathbf m\to R D_t\mathbf m$ and
$\mathbf s_*\to-R\mathbf s_*$ provided we also take
$\lambda\to-\lambda$ and $h\to-R_{zz}h$. Thus, each
reflection relates systems with interchanged diagonal
exchange couplings. Neither reflection alone is a
symmetry at fixed $\lambda\ne 0$.

To compare vortices in the same altermagnet, we use
time reversal $\mathsf T$ and the combined operation
$\mathsf{PCT}$. Time reversal takes $\mathbf m(t)$ to
$-\mathbf m(-t)$ and reverses $h$ at fixed $\lambda$.
At zero field, it is therefore a symmetry of the action.
It reverses $p$ and $s_z$ but preserves $q$, since it
shifts $\phi$ by $\pi$. In $\mathsf{PCT}$, the two sign
changes of $\lambda$ cancel, as do those of $h$. This
operation reverses $q$ while preserving $p$ and $s_z$.
Thus, for symmetry-related stationary vortices at zero
field, $s_z$ is odd in the core polarity and even in
the winding.

\begin{table}
\caption{Transformation of the core polarity $p$, winding
$q$, spin density $s_z$, and vortex velocity $\mathbf V$.
A plus sign indicates no change and a minus sign indicates
a sign reversal. For operations involving $\mathsf T$,
the original fields and velocity are evaluated at $-t$.
The last two columns specify how the exchange parameter
$\lambda$ and applied field $h$ must transform to preserve
the bulk action.}
\label{tab:symmetry}
\begin{ruledtabular}
\begin{tabular}{cccccccc}
Operation & $\mathbf m'$ & $p$ & $q$ & $s_z$
& $\mathbf V$ & $\lambda$ & $h$\\
\hline
$\mathsf P$ & $(m_x,m_y,-m_z)$
& $-$ & $+$ & $+$ & $+$ & $-$ & $+$\\
$\mathsf C$ & $(m_x,-m_y,m_z)$
& $+$ & $-$ & $-$ & $+$ & $-$ & $-$\\
$\mathsf T$ & $-\mathbf m$
& $-$ & $+$ & $-$ & $-$ & $+$ & $-$\\
$\mathsf{PC}$ & $(m_x,-m_y,-m_z)$
& $-$ & $-$ & $-$ & $+$ & $+$ & $-$\\
$\mathsf{PCT}$ & $(-m_x,m_y,m_z)$
& $+$ & $-$ & $+$ & $-$ & $+$ & $+$\\
\end{tabular}
\end{ruledtabular}
\end{table}

\subsection{Spin density and spin current}
\label{sec:spin-current}

In addition to the spin density discussed above,
a stationary vortex supports a circulating spin
current. Both quantities enter the dual description later.
The out-of-plane spin density determines the magnetic
induction, while the current carried by the twist of
the N\'eel order determines the electric field.
We set $h=0$ in deriving the currents
and the dual action. We restore the field in
Sec.~\ref{sec:field}.

The action possesses a continuous $U(1)$ symmetry under
uniform spin rotations about the hard axis
$\hat{\mathbf z}$, implying conservation of the $z$
component of spin angular momentum. To make this symmetry
explicit, we parametrize the N\'eel vector in terms of
its polar and azimuthal angles,
\begin{equation}
    \mathbf m=(\sin\theta\cos\phi,
    \sin\theta\sin\phi,\cos\theta).
\end{equation}
A uniform spin rotation about $\hat{\mathbf z}$ amounts
to a constant shift of the azimuthal angle,
$\phi\to\phi+\alpha$. Consequently, the azimuthal angle
enters the action only through its angular velocity $w=\dot\phi$ and gradient $\mathbf v=\nabla\phi$, which we will treat as independent fields in Sec.~\ref{sec:gauge-field}.

The altermagnetic coupling involves the projections of $\partial_{xy}\mathbf m$ along $\mathbf e_\theta=\partial_\theta\mathbf m$ and $\mathbf e_\phi=(\partial_\phi\mathbf m)/\sin\theta$. Away from the poles, we find
\(\begin{aligned}
 T_\theta&=\mathbf e_\theta\cdot\partial_{xy}\mathbf m
 =\partial_{xy}\theta-\tfrac12\sin(2\theta)\,v_xv_y,\\
 T_\phi&=\mathbf e_\phi\cdot\partial_{xy}\mathbf m
 =\frac{\partial_x(\sin^2\theta\,v_y)+\partial_y(\sin^2\theta\,v_x)}
        {2\sin\theta}.
 \label{eq:projections}
\end{aligned} \)
At fixed $\theta$, $T_\phi$ is linear in $\mathbf v$. We write $T_\phi=\mathcal T_\theta\mathbf v$ and denote the planar limit by $\mathcal T=\mathcal T_{\pi/2}$. The sum $2\mathcal T\mathbf v=\partial_xv_y+\partial_yv_x$ reduces to $2\partial_{xy}\phi$ for a smooth phase, whereas the difference measures the vorticity.

In the local basis, Eq.~\eqref{eq:covariant} becomes
\begin{equation}
 D_t\mathbf m=(\dot\theta-\lambda\mathcal T_\theta\mathbf v)\mathbf e_\theta
 +(w\sin\theta+\lambda T_\theta)\mathbf e_\phi.
 \label{eq:angle}
\end{equation}
The two components determine the kinetic part of the spin Lagrangian,
\(\begin{aligned}
 \mathcal L={}&\tfrac{\chi}{2}(\dot\theta-\lambda\mathcal T_\theta\mathbf v)^2
       +\tfrac{\chi}{2}(w\sin\theta+\lambda T_\theta)^2\\
 &-\tfrac{\rho_s}{2}\big[(\nabla\theta)^2+\sin^2\theta\,\mathbf v^2\big]
 -\tfrac{K}{2}\cos^2\theta .
\end{aligned} \)
The momenta conjugate to $\theta$ and $\phi$ are thus
\begin{equation}
 \pi_\theta=\chi(\dot\theta-\lambda\mathcal T_\theta\mathbf v),\quad
 s_z=\chi\sin\theta\,(w\sin\theta+\lambda T_\theta).
 \label{eq:momenta}
\end{equation}
In particular, $s_z=\hbar S\hat{\mathbf z}\cdot\boldsymbol\ell_*$, in agreement with Eq.~\eqref{eq:spin-saddle}. A uniform precession in the easy plane illustrates the distinction between the staggered tilt $m_z=\cos\theta$ and the net spin density $s_z$. In this case $m_z=0$, while $s_z=\chi\dot\phi$.

To obtain the spin current, we vary $\phi$ at fixed $\theta$. Varying $\mathcal T_\theta\mathbf v$ in the kinetic term gives $-\lambda\pi_\theta\mathcal T_\theta\delta\mathbf v$. To extract the coefficient of $\delta\mathbf v$, we need the spatial adjoint of $\mathcal T_\theta$.
To this end, we use the Pauli matrix $\sigma_x$ to interchange the spatial components of an in-plane vector, $\sigma_x\mathbf v=(v_y,v_x)$. Its eigenvectors lie along the crystal diagonals, $\sigma_x\boldsymbol\delta_\pm=\pm\boldsymbol\delta_\pm$. Then the planar operator and its adjoint are $ \mathcal T\mathbf v=\tfrac12\nabla\cdot(\sigma_x\mathbf v)$ and $\mathcal T^\dagger f=-\tfrac12\sigma_x\nabla f.$
For a nonuniform polar angle, Eq.~\eqref{eq:projections} then gives
\begin{equation}
 \mathcal T_\theta\mathbf v
 =\frac{\mathcal T(\sin^2\theta\,\mathbf v)}{\sin\theta},\quad
 \mathcal T_\theta^\dagger f
 =\sin^2\theta\,\mathcal T^\dagger\!\left(\frac{f}{\sin\theta}\right).
 \label{eq:adjoint}
\end{equation}

We use $x^\mu=(ct,x,y)$ and $\partial_\mu=(\partial_t/c,\nabla)$ and sum repeated Greek indices over $0,x,y$. This notation does not assume Lorentz invariance. Using $\delta(v_xv_y)=(\sigma_x\mathbf v)\cdot\nabla\delta\phi$, we obtain the bulk variation
\begin{equation}
 \delta\mathcal S_{\rm eff}=\int dt\,d^2r\,j_z^\mu\partial_\mu\delta\phi,
 \qquad j_z^\mu=(cs_z,\mathbf j_z).
 \label{eq:variation}
\end{equation}
The spatial components of the spin current are
\begin{equation}
 \mathbf j_z=-\rho_s\sin^2\theta\,\mathbf v
 -\lambda\big(s_z\cos\theta\,\sigma_x\mathbf v
             +\mathcal T_\theta^\dagger\pi_\theta\big).
 \label{eq:spin-current}
\end{equation}
The first term is the exchange current of the AFM. The two terms proportional to $\lambda$ arise from $T_\theta$ and $T_\phi$, respectively. To see their directional dependence, let $\pi_z$ be the momentum conjugate to $m_z=\cos\theta$. Since $\pi_z\dot m_z=\pi_\theta\dot\theta$, we have $\pi_z=-\pi_\theta/\sin\theta$. The $x$ component of Eq.~\eqref{eq:spin-current} reads
\begin{equation}
 (\mathbf j_z)_x=-\sin^2\theta\left(\rho_s v_x+\frac{\lambda}{2}\partial_y\pi_z\right)
          -\lambda s_z v_y\cos\theta .
\end{equation}
Interchanging $x$ and $y$ gives $(\mathbf j_z)_y$. For uniform $m_z$, $s_z$, and $\pi_z$, a twist along $x$ carries a transverse current $(\mathbf j_z)_y=-\lambda m_zs_zv_x$. The twist projects equally onto the two diagonals, but their contributions to the transverse current no longer cancel when $\lambda m_zs_z\ne0$.

We vary the phase at fixed vortex trajectories and winding numbers. Stationarity under smooth, single-valued variations $\delta\phi$ in the bulk gives
\begin{equation}
 \partial_\mu j_z^\mu
 =\partial_t s_z+\nabla\cdot\mathbf j_z=0 .
 \label{eq:continuity}
\end{equation}
This conservation law provides the starting point for
our dual gauge formulation.

\subsection{Winding and topological conservation law}
\label{sec:vortices}
\label{sec:vortex-current}

A moving vortex transports the winding of the azimuthal angle $\phi$. The conservation of winding follows from the topology of the easy-plane order. Let $\beta$ denote the polar angle about a vortex center and consider the configuration $\phi=q\beta+\phi_0$, with $\mathbf m$ lying in the easy plane at infinity. We characterize a smooth vortex by its winding number $q$ and core polarity $p$,
\begin{equation}
 q=\frac{1}{2\pi}\oint_{\rm ccw}\mathbf v\cdot d\mathbf r\in\mathbb Z,
 \qquad p=m_z(0)=\pm1,
 \label{eq:winding}
\end{equation}
where the contour encloses the core and is oriented counterclockwise. Since the two sublattices are distinguishable, $\mathbf m$ and $-\mathbf m$ are distinct states. The angle $\phi$ is thus defined modulo $2\pi$ rather than $\pi$, and the winding number $q$ is an integer. At the vortex center the azimuthal angle becomes ill-defined, while the N\'eel vector remains regular and points along $p\hat{\mathbf z}$.

To express the conservation of winding locally, we collect the phase derivatives into $u_\mu=(w/c,\mathbf v)$, which is single-valued even though $\phi$ is not (the local branches of $\phi$ differ by multiples of $2\pi$). With $\epsilon^{0xy}=1$, we thus define the vortex current
\begin{equation}
 j_{\rm v}^\mu=(c\rho_{\rm v},\mathbf j_{\rm v})
 =\frac{c}{2\pi}\epsilon^{\mu\nu\sigma}\partial_\nu u_\sigma,
 \qquad \partial_\mu j_{\rm v}^\mu=0.
 \label{eq:vortex-current}
\end{equation}
In components, $2\pi\rho_{\rm v}=(\nabla\times\mathbf v)_z$ and $2\pi\mathbf j_{\rm v}=\hat{\mathbf z}\times(\partial_t\mathbf v-\nabla w)$. The continuity equation follows identically, since the divergence of a curl vanishes.

For vortices at positions $\mathbf R_i(t)$, the vortex current takes a simple form. Equation~\eqref{eq:winding} fixes $(\nabla\times\mathbf v_i)_z=2\pi q_i\delta_i$, with $\delta_i=\delta^{(2)}(\mathbf r-\mathbf R_i)$. Since the singular part of the phase translates with the core, $w_i=-\dot{\mathbf R}_i\cdot\mathbf v_i$ and
\begin{equation}
 \partial_t\mathbf v_i-\nabla w_i
   =\dot{\mathbf R}_i\times(\nabla\times\mathbf v_i).
\end{equation}
Substituting into Eq.~\eqref{eq:vortex-current}, we obtain the current carried by the vortex trajectories $X_i^\mu(t)=(ct,\mathbf R_i(t))$,
\begin{equation}
 j_{\rm v}^\mu=\sum_i q_i\dot X_i^\mu\delta_i
             =\sum_i q_i(c,\dot{\mathbf R}_i)\delta_i .
 \label{eq:charges}
\end{equation}
Each vortex thus carries its winding along its trajectory, and the winding enclosed by a contour can change only when a vortex crosses it.

We stress that the conservation of winding is of a different nature from the conservation of spin. Equation~\eqref{eq:continuity} is a Noether law, which relies on the symmetry under spin rotations about the hard axis. The continuity equation in Eq.~\eqref{eq:vortex-current}, in contrast, is an identity. It requires no symmetry and holds for any smooth evolution of the N\'eel order, irrespective of the form of the action. An anisotropy within the easy plane, for example, would spoil the conservation of spin but not that of winding.


\section{Dual electrodynamics}
\label{sec:duality}

\subsection{Derivation of the dual gauge field}
\label{sec:gauge-field}
We now use the two conservation laws,
Eqs.~\eqref{eq:continuity} and~\eqref{eq:vortex-current},
to describe vortices as charges in a dual electromagnetic
medium.
To separate the vortex sources from the response of
the medium, we decompose the azimuthal angle of the
N\'eel vector into smooth and singular parts,
$\phi=\phi_{\rm s}+\phi_{\rm v}$. The smooth part
$\phi_{\rm s}$ is single-valued and carries no winding.
The singular part $\phi_{\rm v}$ accounts for the
winding of the vortices and supplies the source of
the dual gauge field. In terms of the local phase
derivatives, we have
\begin{equation}
    u_\mu=\partial_\mu\phi_{\rm s}+u_\mu^{\rm v},
    \qquad
    u_\mu^{\rm v}=(\dot\phi_{\rm v}/c,
    \nabla\phi_{\rm v}).
    \label{eq:split}
\end{equation}
For example, for a single vortex of winding $q$
centered at $\mathbf R(t)$, we can choose $ \phi_{\rm v}(\mathbf r,t)
    =q\arg[\mathbf r-\mathbf R(t)].$
Adding any smooth, single-valued function to this
phase leaves the winding unchanged.

More generally, a set of vortex trajectories
$\mathbf R_i(t)$ and winding numbers $q_i$ specifies
a vortex history $\mathcal V$. For each such history,
we choose a representative $\phi_{\rm v}$ carrying
the prescribed windings and integrate over the
remaining spin degrees of freedom, $\theta$ and
$\phi_{\rm s}$. We can thus organize the real-time
path integral~\eqref{eq:spin-integral} as
\begin{equation}
    Z\propto\sum_{\mathcal V}
    \int\mathcal D\theta\,\mathcal D\phi_{\rm s}\,
    \mathcal J_\theta\,
    e^{i\mathcal S_{\rm eff}
    [\theta,\phi_{\rm s}+\phi_{\rm v}]/\hbar}.
\end{equation}
Here $\mathcal J_\theta=\prod_x\sin\theta(x)$ is the
angular measure over spacetime cells $x$. For
prescribed vortex trajectories and winding numbers,
the sum over $\mathcal V$ reduces to a single history.

We treat $w$ and $\mathbf v$ as independent fields and impose Eq.~\eqref{eq:split} with a Lagrange multiplier $j_z^\mu$. Using $j_z^\mu u_\mu=s_z w+\mathbf j_z\cdot\mathbf v$, we write
\begin{equation}
 \mathcal L_{\rm P}=\mathcal L
 -j_z^\mu\big(u_\mu-\partial_\mu\phi_{\rm s}-u_\mu^{\rm v}\big).
 \label{eq:parent}
\end{equation}
Integrating over $j_z^\mu$ would recover the spin action. As the coefficient of $\partial_\mu\phi_{\rm s}$, the multiplier $j_z^\mu$ is the Noether current of the parent theory. Stationarity with respect to $w$ and $\mathbf v$ recovers Eqs.~\eqref{eq:momenta} and~\eqref{eq:spin-current}.

At the center of a vortex, the N\'eel vector points
along the hard axis and the azimuthal angle becomes
ill-defined. We therefore separate the contribution
of the vortex cores from that of the surrounding
medium. We denote by $\mathcal S_{\rm c}$ the core
action. The path integral can then be written as
\begin{widetext}
\begin{equation}
\begin{aligned}
 Z\propto{}&\sum_{\mathcal V}
 \int \mathcal D\theta\,\mathcal Dw\,\mathcal D\mathbf v\,
 \mathcal Ds_z\,\mathcal D\mathbf j_z\,
 \mathcal J_\theta\,e^{i\mathcal S_{\rm c}/\hbar}\\[3pt]
 &\times\exp\!\left[\frac{i}{\hbar}\int dt\,d^2r\,(\mathcal L-j_z^\mu u_\mu)\right]
 \times\exp\!\left[\frac{i}{\hbar}\int dt\,d^2r\,j_z^\mu u_\mu^{\rm v}\right]
 \times\int\mathcal D\phi_{\rm s}\,
 \exp\!\left[\frac{i}{\hbar}\int dt\,d^2r\,j_z^\mu\partial_\mu\phi_{\rm s}\right] .
\end{aligned}
\label{eq:factorized}
\end{equation}
\end{widetext}
The three bulk factors in Eq.~\eqref{eq:factorized}
describe the spin dynamics, the coupling to vortices,
and the constraint of spin conservation, respectively.
We remark that, among these factors, only the first depends explicitly
on the altermagnetic coupling $\lambda$. 

We now first integrate out the smooth field $\phi_s$ and  obtain
\begin{equation}
 \int\mathcal D\phi_{\rm s}\,
 \exp{\frac{i}{\hbar}\int dt\,d^2r\,j_z^\mu\partial_\mu\phi_{\rm s}}
 \propto\delta[\partial_\mu j_z^\mu].
 \label{eq:constraint}
\end{equation}
This constraint can be solved by introducing a gauge field $A_\mu=(-a_0,\mathbf a)$, with
\begin{equation}
 j_z^\mu=\epsilon^{\mu\nu\sigma}\partial_\nu A_\sigma
        =\tfrac12\epsilon^{\mu\nu\sigma}f_{\nu\sigma}
        =(b,\,\mathbf e\times\hat{\mathbf z}) .
 \label{eq:map}
\end{equation}
Here, $f_{\mu\nu}=\partial_\mu A_\nu-\partial_\nu A_\mu$.
The dual magnetic induction $b=cs_z$ measures the net spin density and the dual electric field $\mathbf e=\hat{\mathbf z}\times\mathbf j_z$ measures spin transport. For $i=x,y$, we have
\begin{equation}
 b=f_{xy}=(\nabla\times\mathbf a)_z,\qquad
 e_i=f_{i0}=-\partial_i a_0-\dot a_i/c .
 \label{eq:potentials}
\end{equation}
We note that the notion of an emergent electromagnetic field
associated with a magnetic texture is familiar from
the study of electron transport in magnets~\cite{Everschor,schrade,maiani}.
For instance, a moving skyrmion texture generates an
emergent electric field that acts on itinerant
electrons~\cite{Zang,Schulz}. However, the dual electromagnetic
fields introduced here have a different physical
origin. They describe the spin dynamics of the magnet
itself and are thus well defined even in a magnetic
insulator.

Comparing Eqs.~\eqref{eq:map} and \eqref{eq:vortex-current}, we find that the two currents have the same form,
\begin{equation}
 j_z^\mu=\epsilon^{\mu\nu\sigma}\partial_\nu A_\sigma,\qquad
 \frac{2\pi}{c}j_{\rm v}^\mu
 =\epsilon^{\mu\nu\sigma}\partial_\nu u_\sigma^{\rm v}.
\end{equation}
The first relation implements spin conservation. In the second, the smooth phase drops out since $\partial_\nu\partial_\sigma\phi_{\rm s}$ is symmetric in $\nu$ and $\sigma$.

To obtain the vortex coupling in Eq.~\eqref{eq:factorized}, we now integrate by parts to transfer the derivative from $A_\sigma$ to $u_\mu^{\rm v}$. We find
\begin{equation}
\begin{aligned}
 j_z^\mu u_\mu^{\rm v}
 &=\epsilon^{\mu\nu\sigma}u_\mu^{\rm v}\partial_\nu A_\sigma\\
 &=A_\mu\epsilon^{\mu\nu\sigma}\partial_\nu u_\sigma^{\rm v}
   +\partial_\mu(\epsilon^{\mu\nu\sigma}A_\nu u_\sigma^{\rm v}) .
\end{aligned}
 \label{eq:source-derivation}
\end{equation}
The minus sign from integration by parts cancels that from interchanging $\mu$ and $\sigma$ in $\epsilon^{\mu\nu\sigma}$. The second term is a total derivative. Then we have the bulk source coupling
\begin{equation}
 \mathcal L_{\rm src}=\frac{2\pi}{c}A_\mu j_{\rm v}^\mu
 =2\pi\left(-a_0\rho_{\rm v}
                 +\frac{\mathbf a\cdot\mathbf j_{\rm v}}{c}\right).
 \label{eq:source}
\end{equation}
Substituting the vortex current~\eqref{eq:charges} into
Eq.~\eqref{eq:source} and integrating over space, we obtain
\begin{equation}
    \mathcal S_{\rm src}
    =\frac{2\pi}{c}\sum_i q_i
    \int A_\mu(X_i)\,dX_i^\mu,
\end{equation}
which is precisely the minimal coupling of point charges
to a gauge field. A vortex of winding $q$ thus carries
a dual electric charge $2\pi q$, independent of its core
polarity and the exchange difference $\Delta$.

We remark that  the gauge freedom arises because many
potentials $A_\mu$ represent the same conserved
current. Indeed, the gauge transformation
\begin{equation}
    A_\mu\to A_\mu+\partial_\mu\Lambda
\end{equation}
leaves both the field-strength tensor $f_{\mu\nu}$ and
the physical spin current $j_z^\mu$ invariant. 
However, the vortex coupling in Eq.~\eqref{eq:source}
depends explicitly on the gauge potential $A_\mu$.
Its gauge invariance follows from the topological
conservation of winding. Under the above transformation, we obtain
\begin{equation}
\begin{aligned}
    \delta_\Lambda\mathcal S_{\rm src}
    &=\frac{2\pi}{c}\int dt\,d^2r\,
    j_{\rm v}^\mu\partial_\mu\Lambda\\
    &=-\frac{2\pi}{c}\int dt\,d^2r\,
    \Lambda\,\partial_\mu j_{\rm v}^\mu=0,
\end{aligned}
\end{equation}
where we have used Eq.~\eqref{eq:vortex-current}.
The two conservation laws thus play complementary roles
in the dual formulation. While spin conservation allows
us to introduce a dual gauge field, winding conservation
ensures the gauge invariance of its coupling to vortices.

\subsection{Nonlinear electromagnetic action}
\label{sec:dual-action}

The winding fixes the coupling of a vortex to the gauge field. To determine how the medium responds to this source, we derive the bulk action for the gauge field and the staggered tilt. Substituting Eqs.~\eqref{eq:map} and \eqref{eq:source} into the two remaining bulk factors in Eq.~\eqref{eq:factorized}, we obtain
\begin{widetext}
\begin{equation}
 Z\propto\sum_{\mathcal V}
 \int\frac{\mathcal D A_\mu}{\operatorname{Vol}(\mathcal G)}\,
 \mathcal D\theta\,\mathcal J_\theta\,\mathcal D u_\mu\,
 \exp\!\left\{\frac{i}{\hbar}\left[\mathcal S_{\rm c}
 +\int dt\,d^2r\left(\mathcal L-j_z^\mu u_\mu
 +\frac{2\pi}{c}A_\mu j_{\rm v}^\mu\right)\right]\right\}.
 \label{eq:reduced}
\end{equation}
\end{widetext}
Here $j_z^\mu$ is determined by $A_\mu$, while $u_\mu=(w/c,\mathbf v)$ is an independent integration variable. We divide by the volume of the gauge group $\mathcal G$ to count each gauge configuration once.

For a planar AFM outside the cores, $\lambda=0$ and $\theta=\pi/2$. With $\eta_{\mu\nu}=\operatorname{diag}(1,-1,-1)$ the spin Lagrangian is $\rho_s u_\mu u^\mu/2$. Completing the square in $u_\mu$ gives $-j_{z,\mu}j_z^\mu/(2\rho_s)$, with $j_{z,\mu}j_z^\mu=f_{\mu\nu}f^{\mu\nu}/2=b^2-\mathbf e^2$. Thus
\begin{equation}
 \mathcal L_{\rm d}+\mathcal L_{\rm src}
 =-\frac{1}{4\rho_s}f_{\mu\nu}f^{\mu\nu}
 +\frac{2\pi}{c}A_\mu j_{\rm v}^\mu .
 \label{eq:planar-maxwell}
\end{equation}
The single transverse photon is the in-plane spin wave. The inverse stiffness follows from expressing the exchange energy in terms of spin current, $\rho_s(\nabla\phi)^2/2=\mathbf j_z^2/(2\rho_s)$. For example, the circulating current $\mathbf j_z=-\rho_s q\hat{\boldsymbol\beta}/r$ around a vortex gives the radial electric field $\mathbf e=\rho_s q\hat{\mathbf r}/r$ of a point charge.

We now restore the altermagnetic coupling $\lambda$ and allow the staggered tilt to fluctuate. Two terms in Eq.~\eqref{eq:angle} complicate the integral over $u_\mu$. The operator $\mathcal T_\theta$ differentiates $\mathbf v$, and $T_\theta^2$ contains $v_x^2v_y^2$.

We first introduce the momentum $\pi_\theta$ by a Hubbard-Stratonovich transformation,
\begin{equation}
 \frac{\chi}{2}(\dot\theta-\lambda\mathcal T_\theta\mathbf v)^2
 \ \longrightarrow\
 \pi_\theta(\dot\theta-\lambda\mathcal T_\theta\mathbf v)-\frac{\pi_\theta^2}{2\chi}.
 \label{eq:auxiliary}
\end{equation}
Integrating by parts as in Eq.~\eqref{eq:adjoint}, we obtain $-\lambda\mathbf v\cdot\mathcal T_\theta^\dagger\pi_\theta$ in the bulk. To treat the other kinetic term, we shift only the time component of $u_\mu$,
\begin{equation}
 \bar u_\mu=\left(\frac wc+\frac{\lambda T_\theta}{c\sin\theta},\mathbf v\right).
\end{equation}
Since $T_\theta$ is independent of $w$, the shift has unit Jacobian. The azimuthal kinetic term reduces to $\rho_s\sin^2\theta\,\bar u_0^2/2$.
The coupling to the spin current in Eq.~\eqref{eq:reduced} thus becomes
\(\begin{aligned}
 -j_z^\mu u_\mu
 &=-j_z^\mu\bar u_\mu+\frac{\lambda b T_\theta}{c\sin\theta}\\
 &=-j_z^\mu\bar u_\mu+\frac{\lambda b}{c\sin\theta}\partial_{xy}\theta
 -\frac{\lambda b}{c}\cos\theta\,v_xv_y .
\end{aligned}\)
The first term proportional to $\lambda$ couples the spin density to the curvature of the polar angle. The second modifies the stiffness along the two crystal diagonals.

Collecting all terms that depend on $\bar u_\mu$, we obtain a local quadratic form,
\begin{equation}
 \mathcal L_{\bar u}=\tfrac12\bar u_\mu\mathsf Q^{\mu\nu}\bar u_\nu
 -\bar j^\mu\bar u_\mu, \;\text{with}\; \mathsf Q=\begin{pmatrix}\rho_s\sin^2\theta&0\\0&-\mathsf M\end{pmatrix}.
 \label{eq:phase-block}
\end{equation}
Here $\bar j^\mu=(b,-\mathbf U)$, $\mathbf U=\hat{\mathbf z}\times\mathbf e-\lambda\mathcal T_\theta^\dagger\pi_\theta$, and
\begin{equation}
 \mathsf M=\rho_s\sin^2\theta\,\mathsf I+\frac{\lambda b}{c}\cos\theta\,\sigma_x,
 \label{eq:matrix}
\end{equation}
where $\mathsf I$ is the two-dimensional identity. In obtaining $\mathsf M$, we used $2v_xv_y=\mathbf v\cdot\sigma_x\mathbf v$.
We remark that the polar momentum enters the linear term through $\bar j^\mu=j_z^\mu+(0,\lambda\mathcal T_\theta^\dagger\pi_\theta)$. Only $j_z^\mu$ is constrained by spin conservation.

Completing the square gives the stationary twist $\mathbf v=\mathsf M^{-1}\mathbf U$ and the stationary value $\bar u_0=b/(\rho_s\sin^2\theta)$. The integration over $\bar u_0$ cancels the angular measure, while the spatial components give a field-dependent determinant (Appendix~\ref{app:technical}). Thus, we finally obtain
\begin{widetext}
\begin{equation}
 Z\propto\sum_{\mathcal V}
 \int \frac{\mathcal D A_\mu}{\operatorname{Vol}(\mathcal G)}\,
 \mathcal D\theta\,\mathcal D\pi_\theta\,
 \prod_x[\det\mathsf M(x)]^{-1/2}\,
 e^{i\mathcal S_{\rm d}/\hbar},
 \qquad
 \mathcal S_{\rm d}=\mathcal S_{\rm c}
 +\int dt\,d^2r\left(\mathcal L_{\rm d}+\frac{2\pi}{c}A_\mu j_{\rm v}^\mu\right),
 \label{eq:dual-total}
\end{equation}
\nopagebreak[4]
where
\begin{equation}
 \mathcal L_{\rm d}=
 \pi_\theta\dot\theta-\frac{\pi_\theta^2}{2\chi}
 -\frac{\rho_s}{2}(\nabla\theta)^2-\frac K2\cos^2\theta
 -\frac{b^2}{2\rho_s\sin^2\theta}
 +\frac{\lambda b}{c\sin\theta}\,\partial_{xy}\theta
 +\frac12\mathbf U^{\mathsf T}\mathsf M^{-1}\mathbf U .
 \label{eq:dual}
\end{equation}
\end{widetext}
Equations~\eqref{eq:dual-total} and \eqref{eq:dual} give the dual of the retained spin action. We stress that the Gaussian integration requires no expansion in $\lambda$. 

We first separate the effect of the staggered tilt from that of the exchange difference $\Delta$. For an ordinary AFM, setting $\lambda=0$ in Eqs.~\eqref{eq:phase-block} and \eqref{eq:matrix} gives $\bar j^\mu=j_z^\mu$. The quadratic form and the electromagnetic part of Eq.~\eqref{eq:dual} then reduce to
\begin{equation}
 \mathsf Q^{\mu\nu}=\rho_s\sin^2\theta\,\eta^{\mu\nu},\qquad
 \mathcal L_{\rm em}
 =-\frac{f_{\mu\nu}f^{\mu\nu}}{4\rho_s\sin^2\theta}.
\end{equation}
Tilting the N\'eel vector out of the plane reduces the stiffness against an azimuthal twist by a factor $\sin^2\theta=1-m_z^2$. The polar mode $(\theta,\pi_\theta)$ thus decouples from the dual photon to quadratic order about a uniform in-plane state. For finite $\lambda$, the term proportional to $b\,\partial_{xy}\theta$ and the cross term in $\mathbf U^{\mathsf T}\mathsf M^{-1}\mathbf U$ mix the two modes already at this order. These couplings break the Lorentz symmetry of Eq.~\eqref{eq:planar-maxwell}. The gauge representation of the spin current in Eq.~\eqref{eq:map} relies only on spin conservation.

The dependence of the spin stiffness on the net spin
density in Eq.~\eqref{eq:matrix} can be understood
directly from the microscopic exchange interactions.
Recall that the stronger exchange bonds on the two
sublattices lie along mutually perpendicular crystal
diagonals. When the two sublattice spins are
antiparallel, their contributions to the anisotropy
of the spin stiffness cancel. A finite canting of
the spins can upset this cancellation.

To see how this occurs, consider a uniform twist
of the spins about $\hat{\mathbf z}$ at fixed polar
angles. Since the twist changes only the in-plane
components of the spins, its exchange energy cost
on each sublattice is proportional to the square
of the corresponding in-plane projection,
$|\mathbf n_{\alpha,\parallel}|^2=1-n_{\alpha,z}^2$,
where $\alpha=A,B$. Comparing the energy densities
$\mathcal E_\pm$ for twists of equal magnitude along
$\boldsymbol\delta_\pm$, we obtain from
Eqs.~\eqref{eq:canting} and~\eqref{eq:diagonal}
\begin{equation}
    \mathcal E_+-\mathcal E_-
    =S^2\Delta(n_{B,z}^2-n_{A,z}^2)\mathbf v^2
    \simeq\lambda s_zm_z\mathbf v^2,
\end{equation}
where we used $s_z=\hbar S\ell_z$ and retained terms
to first order in the canting.
For $s_zm_z>0$, the spin on sublattice $A$ has the
larger in-plane projection. The twist thus costs more
energy along the diagonal with the stronger exchange
on $A$, i.e., along $\boldsymbol\delta_+$ for
$J_2>J_1$. Reversing $s_z$ at fixed $m_z$ interchanges
the lengths of the two in-plane projections and
thereby rotates the direction of maximum spin
stiffness by $90^\circ$.

This dependence of the spin stiffness on the net spin
density also explains how a Gaussian integration over
the spin twist gives rise to nonlinear electrodynamics.
The action is quadratic in $\mathbf v$ at fixed
$b=cs_z$ and $\theta$. Upon integrating out $\mathbf v$,
the inverse stiffness $\mathsf M^{-1}$ determines the
electric response of the dual medium. Since the
stiffness itself depends on the magnetic induction
$b$, the electric and magnetic fields become coupled.

To see this explicitly, consider the part of the
dual Lagrangian~\eqref{eq:dual} quadratic in the
electric field. Inverting $\mathsf M$, we obtain
\begin{align}
    \mathcal L_{ee}
    &=\frac12(\hat{\mathbf z}\times\mathbf e)
    \cdot\mathsf M^{-1}
    (\hat{\mathbf z}\times\mathbf e)
    \notag\\
    &=\frac{\rho_s\sin^2\theta\,\mathbf e^2
    +2(\lambda b/c)\cos\theta\,e_xe_y}
    {2[\rho_s^2\sin^4\theta
    -(\lambda b/c)^2\cos^2\theta]}.
    \label{eq:nonlinear-field}
\end{align}
Expanding Eq.~\eqref{eq:nonlinear-field} to first
order in $\lambda$, we identify the nonlinear
magnetoelectric interaction
\begin{equation}
    \mathcal L_{\rm me}
    =\frac{\lambda}{c\rho_s^2\sin^4\theta}
    m_z b e_xe_y.
    \label{eq:magnetoelectric}
\end{equation}
We note that, in a uniform easy-plane ground state, $m_z$, $b$, and $\mathbf e$ all vanish.
The magnetoelectric interaction is thus fourth order
in fluctuations and does not enter the linear
spin-wave theory. The situation changes in the
presence of a vortex. However, the spin current circulating
around the vortex gives rise to a finite electric
field already in equilibrium. In this background,
the two factors of the electric field in
Eq.~\eqref{eq:magnetoelectric} can be replaced by
their equilibrium values, leaving a bilinear coupling
between the net and staggered spins. The nonlinear
magnetoelectric interaction can thus manifest itself
already in linear response. We explore the physical
consequences of this observation in
Sec.~\ref{sec:medium}.

\subsection{Maxwell equations and constitutive relations}
\label{sec:maxwell}

To determine the fields generated by a vortex, we
need both Maxwell's equations and the constitutive
relations of the dual medium. The former relate the
fields to the vortex charge and current, while the
latter describe the response of the magnet. We first
define the electric displacement $\mathbf D$ and
magnetic field intensity $H$ through the variation
of the dual Lagrangian,
\begin{equation}
    \delta\mathcal L_{\rm d}
    =\mathbf D\cdot\delta\mathbf e-H\delta b,
\end{equation}
where we hold the polar angle $\theta$ and its conjugate
momentum $\pi_\theta$ fixed.

The physical interpretation of these fields can be
obtained directly from the spin representation. To
this end, let us return to Eq.~\eqref{eq:reduced},
prior to integrating out the phase derivatives
$u_\mu=(w/c,\mathbf v)$. Recall that the Gaussian
integration in Eq.~\eqref{eq:phase-block} amounts to evaluating the action at
its stationary point with respect to $w$ and $\mathbf v$.
Consequently, their implicit dependence on the gauge
potential does not contribute to the first variation
of the action. We can thus evaluate the variation of
the bulk Lagrangian at fixed $u_\mu$. Using
Eq.~\eqref{eq:map}, we obtain
\begin{equation}
    \delta\mathcal L_{\rm d}=-u_\mu\,\delta j_z^\mu= (\mathbf v\times\hat{\mathbf z})
    \cdot\delta\mathbf e
    -\frac{w}{c}\delta b
\end{equation}
Comparing the two expressions, we identify
\begin{equation}
    \mathbf D=\frac{\partial\mathcal L_{\rm d}}
    {\partial\mathbf e}
    =\mathbf v\times\hat{\mathbf z},
    \qquad
    H=-\frac{\partial\mathcal L_{\rm d}}{\partial b}
    =\frac{w}{c}.
\end{equation}
Here $u_\mu=(H,\hat{\mathbf z}\times\mathbf D)$
denotes the phase derivatives evaluated at the
stationary point. 
We thus arrive at a simple physical picture.
The electric displacement $\mathbf D$ measures the
spatial twist of the N\'eel order, while the electric
field $\mathbf e$ measures the spin current carried
by this twist. Similarly, the magnetic field intensity
$H$ measures the precession rate of the N\'eel order,
while the magnetic induction $b$ measures the
accumulation of spin angular momentum. The constitutive
relations of the dual medium thus describe how the
net spin density and spin current respond to the
temporal and spatial variations of the N\'eel order.
These correspondences are summarized in
Table~\ref{tab:map}.

\begin{table}[t]
\caption{Dual electromagnetic quantities and their spin
counterparts in an easy-plane altermagnet. Here $q$
denotes the vortex winding number and $c$ the
spin-wave velocity.}
\label{tab:map}
\begin{ruledtabular}
\begin{tabular}{ll}
Dual quantity & Magnetic interpretation\\
\hline
Electric charge $2\pi q$
& Winding times $2\pi$\\
Magnetic induction $b$
& Spin accumulation $cs_z$\\
Electric field $\mathbf e$
& Spin current $\hat{\mathbf z}\times\mathbf j_z$\\
Electric displacement $\mathbf D$
& Twist $\nabla\phi\times\hat{\mathbf z}$\\
Magnetic intensity $H$
& Precession rate $\dot\phi/c$\\
\end{tabular}
\end{ruledtabular}
\end{table}

In the spin description, conservation of spin follows
from the equation of motion for the azimuthal angle
$\phi$, while the relation between the vortex current
and the phase gradients, Eq.~\eqref{eq:vortex-current},
is a topological identity. Under duality these two
relations exchange roles.

To see this, we vary the dual action with respect to
$A_\mu$ at fixed $\theta$, $\pi_\theta$, and vortex
trajectories. Using
$\delta j_z^\mu=\epsilon^{\mu\nu\sigma}
\partial_\nu\delta A_\sigma$,
we obtain, upon including the source term
in Eq.~\eqref{eq:source},
\begin{equation}
    \delta\mathcal S_{\rm d}
    =\int dt\,d^2r\,\delta A_\mu
    \left(
    \frac{2\pi}{c}j_{\rm v}^\mu
    -\epsilon^{\mu\nu\sigma}\partial_\nu u_\sigma
    \right).
\end{equation}
Stationarity of the action thus yields $ \epsilon^{\mu\nu\sigma}\partial_\nu u_\sigma
    ={2\pi}j_{\rm v}^\mu/c,$
which is precisely Eq.~\eqref{eq:vortex-current}.
The topological relation defining the vortex current
has thus become the equation of motion for the dual
gauge field.

Conversely, spin conservation is automatically satisfied
for any gauge potential $A_\mu$, as a consequence of
the Bianchi identity, $\partial_\mu j_z^\mu
    =\partial_0 f_{xy}+\partial_x f_{y0}
    +\partial_y f_{0x}\equiv0.$
This interchange between equations of motion and
identities is summarized in Table~\ref{tab:conservation}.

Expressing these relations in terms of the electromagnetic
fields introduced above, we arrive at Maxwell's equations
in $(2+1)$ dimensions,
\begin{equation}
\begin{aligned}
    \nabla\cdot\mathbf D
    &=2\pi\rho_{\rm v},\\
    (\nabla\times\mathbf e)_z+\frac{1}{c}\dot b
    &=0,\\
    \dot{\mathbf D}
    +c\,\hat{\mathbf z}\times\nabla H
    &=-2\pi\mathbf j_{\rm v}.
\end{aligned}
\label{eq:maxwell}
\end{equation}
Here Gauss's law and the Amp\`ere--Maxwell law follow from
the temporal and spatial components of the gauge-field
equation of motion, respectively. Faraday's law, on the
other hand, expresses the conservation of spin angular
momentum. Taking the divergence of the Amp\`ere--Maxwell
law and invoking Gauss's law, we recover the conservation
of winding, $\partial_\mu j_{\rm v}^\mu=0$. 

We note that Maxwell's equations retain their familiar linear
form even though the dual action is nonlinear.
For example, Gauss's law fixes the flux of $\mathbf D$
through a contour enclosing a vortex. The spin current
carried by the corresponding twist depends on the
medium. The constitutive relations give the electric
field $\mathbf e$ and magnetic field intensity $H$
in terms of the displacement, the induction $b$,
and the polar degree of freedom.

We now derive these relations directly from the
dual Lagrangian~\eqref{eq:dual}. The electric
field $\mathbf e$ enters through $\mathbf U$, while
the magnetic induction $b$ enters both explicitly
and through the stiffness matrix $\mathsf M$.
In evaluating $H=-\partial\mathcal L_{\rm d}/\partial b$
at fixed $\mathbf e$, we must therefore account for
the variation of $\mathsf M^{-1}$.

Varying $\mathbf U$ and $\mathsf M$ as defined in
Sec.~\ref{sec:dual-action} at fixed $\theta$ and
$\pi_\theta$, we obtain 
\begin{equation}
    \delta\mathbf U=\hat{\mathbf z}\times\delta\mathbf e,
    \qquad
    \delta\mathsf M
    =\frac{\lambda}{c}\cos\theta\,\sigma_x\,\delta b .
\end{equation}
To vary the last term in Eq.~\eqref{eq:dual}, we use
$\delta\mathsf M^{-1}
=-\mathsf M^{-1}(\delta\mathsf M)\mathsf M^{-1}$
and recall that $\mathbf v=\mathsf M^{-1}\mathbf U$.
Since $\mathsf M$ is symmetric, we obtain
\(   \delta\left(\tfrac12\mathbf U^{\mathsf T}
    \mathsf M^{-1}\mathbf U\right)=(\mathbf v\times\hat{\mathbf z})
    \cdot\delta\mathbf e -\frac{\lambda}{c}\cos\theta\,v_xv_y\,\delta b.  \)
Including the remaining terms that depend
on $b$ and comparing with
$\delta\mathcal L_{\rm d}=\mathbf D\cdot\delta\mathbf e
-H\delta b$, we find $ \mathbf D=\mathbf v\times\hat{\mathbf z}$ and 
\(  H=\frac{b}{\rho_s\sin^2\theta}
    -\frac{\lambda}{c\sin\theta}\partial_{xy}\theta
    +\frac{\lambda}{c}\cos\theta\,v_xv_y.  \)

To express both $\mathbf e$ and $H$ in terms of
$\mathbf D$ and $b$, we substitute
$\mathbf v=\hat{\mathbf z}\times\mathbf D$
into $\mathsf M\mathbf v=\mathbf U$ and take the cross
product with $\hat{\mathbf z}$ on the right. Using $(\sigma_x\mathbf v)\times\hat{\mathbf z}
    =-\sigma_x\mathbf D$ and $v_xv_y=-D_xD_y$,
we obtain the following constitutive relations
\begin{equation}
\begin{aligned}
    \mathbf e
    &=\rho_s\sin^2\theta\,\mathbf D
    -\frac{\lambda b}{c}\cos\theta\,\sigma_x\mathbf D -\lambda\hat{\mathbf z}\times
    (\mathcal T_\theta^\dagger\pi_\theta),\\
    H&=\frac{b}{\rho_s\sin^2\theta}
    -\frac{\lambda}{c\sin\theta}\partial_{xy}\theta
    -\frac{\lambda}{c}\cos\theta\,D_xD_y .
\end{aligned}
\label{eq:constitutive}
\end{equation}
The dependence of the stiffness on $b$ thus gives rise
to two complementary effects. The magnetic induction
modifies the electric response, and the electric
displacement contributes to the magnetic field intensity
through the product $D_xD_y$.

For an ordinary AFM with the N\'eel vector confined
to the easy plane ($\lambda=0$, $\theta=\pi/2$),
we recover $\mathbf e=\rho_s\mathbf D$ and
$b=\rho_s H$, in agreement with
Eq.~\eqref{eq:planar-maxwell}.

\begin{table}[t]
\caption{Spin and winding conservation under duality. The continuity equation for the $U(1)$ Noether current becomes Faraday's law. Taking the spacetime divergence of the equation for $A_\mu$ gives winding conservation, as required by gauge invariance of the vortex coupling.}
\label{tab:conservation}
\begin{ruledtabular}
\begin{tabular}{lll}
Relation & Spin theory & Dual gauge theory\\
\hline
$\partial_\mu j_z^\mu=0$ & Equation for $\phi$ & Bianchi identity\\[2pt]
$\epsilon^{\mu\nu\sigma}\partial_\nu u_\sigma=\tfrac{2\pi}{c}j_{\rm v}^\mu$ & Definition of $j_{\rm v}^\mu$ & Equation for $A_\mu$\\[2pt]
$\partial_\mu j_{\rm v}^\mu=0$ & Topological identity & Source constraint
\end{tabular}
\end{ruledtabular}
\end{table}

An immediate consequence of Eq.~\eqref{eq:constitutive}
is that a stationary texture can carry a finite spin
density even in the absence of an applied field.
Indeed, setting $H=0$, we find
\begin{equation}
    s_z=\chi\lambda\sin\theta\left(
    \partial_{xy}\theta
    +\sin\theta\cos\theta\,D_xD_y\right).
\end{equation}
The first contribution arises from the spatial
variation of the polar angle and the second from
the azimuthal twist. Both contribute to the spin
quadrupole of a vortex, as we show in
Sec.~\ref{sec:static-spin}.

To isolate the effect of the twist, let us consider
a uniform phase gradient and hold the polar angle
$\theta$ fixed in space and time. In this case,
$\pi_\theta=\partial_{xy}\theta=0$, and
Eq.~\eqref{eq:constitutive} reduces to
\(\begin{aligned}
    \mathbf e
    &=\rho_s\sin^2\theta\,\mathbf D
    -\lambda m_zs_z\,\sigma_x\mathbf D,\\
    H&=\frac{b}{\rho_s\sin^2\theta}
    -\frac{\lambda m_z}{c}D_xD_y ,
\end{aligned}\)
where $m_z=\cos\theta$. The first relation shows
that the spin current carried by a given twist
depends on the spin density. Conversely, the twist
modifies the spin density at a given precession rate.

Both effects originate from the same magnetoelectric
interaction. To see this, we evaluate the change in
the energy density at fixed $\theta$. Using
$(\sigma_x\mathbf D)\cdot d\mathbf D=d(D_xD_y)$,
we obtain
\(\begin{aligned}
    d\mathcal U
    &=\mathbf e\cdot d\mathbf D+H\,db\\
    &=\rho_s\sin^2\theta\,\mathbf D\cdot d\mathbf D
    +\frac{b\,db}{\rho_s\sin^2\theta}
    -\frac{\lambda m_z}{c}\,d(bD_xD_y).
\end{aligned}\)
We then find the field-dependent part of
the energy density,
\begin{equation}
    \mathcal U
    =\frac{\rho_s\sin^2\theta}{2}\mathbf D^2
    +\frac{b^2}{2\rho_s\sin^2\theta}
    -\frac{\lambda}{c}m_z bD_xD_y .
    \label{eq:U}
\end{equation}
In spin variables, the last term takes the form $\mathcal U_{\rm me}=\lambda m_zs_zv_xv_y.$
For twists of equal magnitude along the two crystal
diagonals $\boldsymbol\delta_\pm$, we have
$v_xv_y=\pm\mathbf v^2/2$. We thus recover the
difference in twist energies obtained directly from
the microscopic exchange couplings in
Sec.~\ref{sec:dual-action}.

The difference in twist energies also makes spin
transport anisotropic. Since $\boldsymbol\delta_\pm$ are
eigenvectors of $\sigma_x$ with eigenvalues $\pm1$,
the permittivities along the two diagonals at fixed
$b$ and $\theta$ are given by
\begin{equation}
    D_\pm=\varepsilon_\pm e_\pm,\qquad
    \varepsilon_\pm^{-1}
    =\rho_s\sin^2\theta\mp\lambda m_zs_z .
\end{equation}
A twist along $\boldsymbol\delta_+$ gives rise to
an electric displacement along $\boldsymbol\delta_-$
and vice versa. Rotating back to the spin variables,
we obtain $ j_{z,\pm}=-\varepsilon_{\mp}^{-1}v_\pm.$
For $\lambda m_zs_z>0$, a twist of given magnitude
thus carries the largest spin current along
$\boldsymbol\delta_+$. Reversing the spin density
at fixed tilt rotates the preferred direction of
spin transport by $90^\circ$. The symmetric
off-diagonal response has the same tensor form as
the linear magneto-birefringence in
MnF$_2$~\cite{Sunko,Higuchi}.

In the absence of precession, the spin density induced
by a uniform twist is itself quadratic in the twist,
$s_z=\chi\lambda\sin^2\theta\,m_zD_xD_y$. Substituting
this result into the spin current gives a cubic
correction at fixed tilt.

The magnetoelectric interaction also exerts a
generalized force on the staggered tilt. At fixed
$\mathbf D$ and $b$, its contribution is
\begin{equation}
    -\frac{\partial\mathcal U_{\rm me}}{\partial m_z}
    =\lambda s_zD_xD_y .
\end{equation}
Note that this force can be finite even when the
N\'eel vector lies in the easy plane. Around a
vortex, both factors of $\mathbf D$ are already
present in equilibrium. The force is therefore
linear in the spin density induced by an applied
field or by vortex motion. We explore the consequences
of this observation in Sec.~\ref{sec:medium}.

For a general texture, Eq.~\eqref{eq:constitutive}
involves both $\theta$ and $\pi_\theta$. To close
Maxwell's equations, we need the equations of motion
for these two variables. The first of
Eqs.~\eqref{eq:momenta} gives
\begin{equation}
    \dot\theta=\frac{\pi_\theta}{\chi}
    +\lambda\mathcal T_\theta\mathbf v .
    \label{eq:tilt-rate}
\end{equation}
To obtain the equation for $\pi_\theta$, we vary
the parent Lagrangian~\eqref{eq:parent} with respect
to $\theta$ at fixed $w$ and $\mathbf v$. To obtain the equation of motion for $\pi_\theta$,
we vary the parent Lagrangian~\eqref{eq:parent}
with respect to $\theta$ at fixed $w$ and
$\mathbf v$, taking into account the dependence
of both $T_\theta$ and $T_\phi$ on $\theta$.
After integrating by parts and substituting
$s_z=b/c$ and $w=cH$, we find
\begin{equation}
\begin{aligned}
    \dot\pi_\theta
    &=\rho_s\left[\nabla^2\theta
    +\tfrac12\sin(2\theta)(\xi^{-2}-\mathbf v^2)\right]\\
    &\quad+bH\cot\theta\\
    &\quad+\frac{\lambda}{c}\left[
    \partial_{xy}\!\left(\frac{b}{\sin\theta}\right)
    -\frac{b\cos(2\theta)}{\sin\theta}v_xv_y\right]\\
    &\quad+\lambda\cos\theta\left[
    (\sigma_x\mathbf v)\cdot\nabla\pi_\theta
    +\pi_\theta\mathcal T\mathbf v\right],
\end{aligned}
\label{eq:tilt-closure}
\end{equation}
where $\mathbf v=\hat{\mathbf z}\times\mathbf D$
and $\xi=\sqrt{\rho_s/K}$.

The first line of Eq.~\eqref{eq:tilt-closure} describes
the competition between exchange and easy-plane
anisotropy. For a unit vortex, $\mathbf v^2\simeq1/r^2$
becomes comparable to $\xi^{-2}$ at $r\sim\xi$.
Closer to the center, the N\'eel vector can lower the
exchange energy of the twist by tilting out of the
easy plane. This is the origin of the vortex core.
The terms proportional to $\lambda$ also allow a
moving vortex to induce a tilt far outside the core
(Sec.~\ref{sec:moving-vortex}).

Equations~\eqref{eq:maxwell}, \eqref{eq:constitutive},
\eqref{eq:tilt-rate}, and \eqref{eq:tilt-closure}
form a closed set for prescribed vortex trajectories.

\subsection{Elementary excitations and effective gauge action}
\label{sec:gauge-action}\label{sec:response}

In an ordinary easy-plane AFM, the gapless in-plane
spin wave plays the role of the dual photon, while
out-of-plane oscillations of the N\'eel vector
give rise to a gapped mode. In the altermagnet,
the exchange difference couples these two modes
already at quadratic order (Sec.~\ref{sec:dual-action}).
To determine how this coupling affects their dispersion
and polarization, we first consider small oscillations
about a uniform ground state in the easy plane.

In the absence of vortices,
$j_{\rm v}^\mu=0$, the equation of motion for
$A_\mu$ gives $\partial_\mu u_\nu=\partial_\nu u_\mu$.
We can therefore write $u_\mu=\partial_\mu\phi$
locally for a smooth phase $\phi$.
A mode that decouples from the gauge field, such as
the gapped mode in an ordinary AFM, need not appear
in the gauge-field propagator. We therefore determine
both normal modes in the spin representation before
integrating out the staggered tilt.

Expanding Eq.~\eqref{eq:lagrangian} to second order
in the two transverse deviations $\phi$ and $m_z$
about $\mathbf m=\hat{\mathbf x}$, we obtain
\begin{align}
    \frac{2\mathcal L^{(2)}}{\chi}
    &=(\dot\phi-\lambda\partial_{xy}m_z)^2
    +(\dot m_z+\lambda\partial_{xy}\phi)^2\notag\\
    &\quad-c^2[(\nabla\phi)^2+(\nabla m_z)^2]
    -\Omega^2m_z^2 .
    \label{eq:quadratic-spin}
\end{align}
For a plane wave proportional to
$e^{i\mathbf k\cdot\mathbf r-i\omega t}$, we define
$d_{\mathbf k}=\lambda k_xk_y$ and
$X=c^2k^2-d_{\mathbf k}^2-\omega^2$.
The equations of motion for the two amplitudes read
\begin{equation}
    \begin{pmatrix}
        X & -2i\omega d_{\mathbf k}\\
        2i\omega d_{\mathbf k} & X+\Omega^2
    \end{pmatrix}
    \begin{pmatrix}
        \phi\\ m_z
    \end{pmatrix}
    =0 .
    \label{eq:mode-matrix}
\end{equation}
The two terms linear in $\lambda$ in
Eq.~\eqref{eq:quadratic-spin} contribute equally
to the off-diagonal matrix elements. Setting the
determinant to zero, we find
$X(X+\Omega^2)=4\omega^2d_{\mathbf k}^2$, which gives
\begin{align}
    \omega_\pm^2
    & = c^2k^2+d_{\mathbf k}^2+\frac{\Omega^2}{2}
    \notag\\
    &\quad\pm\sqrt{\frac{\Omega^4}{4}
    +2d_{\mathbf k}^2(2c^2k^2+\Omega^2)} .
    \label{eq:dispersion}
\end{align}
For $\lambda=0$, we recover the gapless acoustic
mode, $\omega_-=ck$, and the gapped mode,
$\omega_+=\sqrt{c^2k^2+\Omega^2}$. Along either
crystal axis, $d_{\mathbf k}=0$, and the two modes
remain decoupled even for finite $\lambda$. In the
spin-rotation-invariant limit ($\Omega=0$), the
circular polarizations $m_z=i\sigma\phi$ give the
two branches $\omega_\sigma=ck+\sigma d_{\mathbf k}$
in Eq.~\eqref{eq:chiral}. Here $\sigma=\pm1$ labels
the sense of precession, whereas the subscripts
$\pm$ in Eq.~\eqref{eq:dispersion} label the higher
and lower frequencies, respectively. The higher-frequency mode thus reverses its sense
of precession when $d_{\mathbf k}$ changes sign.

For finite easy-plane anisotropy ($\Omega>0$), the
relative amplitude and phase of the staggered tilt
and the in-plane oscillation determine the polarization
of the acoustic mode. From the second row of
Eq.~\eqref{eq:mode-matrix}, we find
\begin{equation}
    \frac{m_z}{\phi}
    =-\frac{2i\omega_-d_{\mathbf k}}{X_-+\Omega^2},
    \qquad
    X_-=c^2k^2-d_{\mathbf k}^2-\omega_-^2 .
    \label{eq:acoustic-polarization}
\end{equation}
For $d_{\mathbf k}\ne0$, the two transverse components
of the N\'eel vector oscillate a quarter period out
of phase, giving rise to an elliptically polarized
spin wave.

The dispersion depends only on $d_{\mathbf k}^2$,
whereas the ratio $m_z/\phi$ retains the sign of
$d_{\mathbf k}$. Along the two crystal diagonals,
we have $d_{\mathbf k}=\pm\lambda k^2/2$. Acoustic
waves of the same wave number propagating along
these diagonals thus have identical frequencies
but opposite senses of precession.

For propagation away from the crystal axes, the
in-plane oscillation drives the staggered tilt to
first order in $\lambda$. The torque exerted by
this tilt on the in-plane order brings in a second
factor of $\lambda$. Thus, at fixed $\mathbf k$ and
finite $\Omega$, the leading change in polarization
is linear in $\lambda$, whereas the frequency shift
is quadratic. This anisotropy of the polarization is
present even in the absence of damping. In itinerant
altermagnets, decay into Stoner excitations can also
give the magnon lifetime a strong directional
dependence~\cite{Costa}.

We restrict our discussion to long wavelengths.
Since
\begin{equation}
    \omega_+^2\omega_-^2
    =(c^2k^2-d_{\mathbf k}^2)
    (c^2k^2+\Omega^2-d_{\mathbf k}^2),
\end{equation}
both modes are stable for $d_{\mathbf k}^2<c^2k^2$
at $k\ne0$. At short wavelengths, other fourth-order
gradients omitted in Eq.~\eqref{eq:lagrangian} can
contribute at the same order as $d_{\mathbf k}^2$.

The same mode mixing affects the fields generated
by moving vortices. To describe this response in
terms of the gauge field alone, we return to the
dual Lagrangian~\eqref{eq:dual} and integrate out
the staggered tilt $m_z$ and its conjugate momentum
$\pi_z$. We now restore the coupling $\mathcal L_{\rm src}$
to the vortex current [Eq.~\eqref{eq:source}].
Within the quadratic approximation, the resulting
action describes the bulk response outside the cores
to prescribed vortex trajectories.

To express the mixed derivative of the azimuthal
angle in terms of the dual fields, we introduce
the differential operator
\begin{equation}
    F[\mathbf X]\equiv
    \mathcal T(\hat{\mathbf z}\times\mathbf X)
    =\tfrac12(\partial_x X_x-\partial_y X_y).
\end{equation}
Since $\hat{\mathbf z}\times\mathbf D=\nabla\phi$
away from the vortex cores, we have
$F[\mathbf D]=\partial_{xy}\phi$.
As shown in Appendix~\ref{app:gauge}, integrating
out $\pi_z$ introduces the operator $ \mathcal N=\left(1+{\lambda^2}
    \nabla^2/{4c^2} \right)^{-1}.$
The part of the action involving the tilt then takes
the form $\int dt\,d^2r\,\left(
    - m_z\mathcal K_m m_z/2+m_zJ_m\right),$
where
\(\begin{aligned}
    \mathcal K_m
    &=\chi(\mathcal N\partial_t^2-c^2\nabla^2+\Omega^2),\\
    J_m&=-\lambda\left(
    \frac{\mathcal N}{c^2}\partial_t F[\mathbf e]
    +\frac{\partial_{xy}b}{c}\right).
    \label{eq:tilt-source}
\end{aligned}\)
The two terms in $J_m$ describe how a time-dependent
spin current and a spatially varying spin density,
respectively, drive the staggered tilt. Completing
the square in $m_z$ and integrating it out, we obtain,
up to a field-independent determinant,
\begin{align}
    \mathcal L_{\rm gauge}^{(2)}
    & =\frac{\mathbf e^2-b^2}{2\rho_s}
    +\frac{\chi\lambda^2}{2\rho_s^2}
    F[\mathbf e]\mathcal N F[\mathbf e]\notag\\
    &\quad+\tfrac12 J_m\mathcal K_m^{-1}J_m
    +\mathcal L_{\rm src}.
    \label{eq:gauge-action}
\end{align}
In the absence of altermagnetic exchange
($\lambda=0$), it reduces
to the Maxwell action~\eqref{eq:planar-maxwell}
of a planar AFM. The altermagnetic exchange modifies
the electromagnetic response of the dual medium
in two ways. The second term in
Eq.~\eqref{eq:gauge-action} introduces a
wave-vector dependence into the electric response.
The third term describes the feedback of the
staggered tilt on the electromagnetic fields.

To understand the origin of this feedback, recall
that the electric and magnetic fields act as a
source $J_m$ for the staggered tilt
[Eq.~\eqref{eq:tilt-source}]. In the absence of
an independent excitation of the polar mode,
the induced tilt is given by $m_z=\mathcal K_m^{-1}J_m,$
where we use the retarded inverse for the causal
response. The induced tilt, in turn, modifies
the dynamics of the electromagnetic fields through
the term $J_m\mathcal K_m^{-1}J_m/2$ in
Eq.~\eqref{eq:gauge-action}. The dynamics of the
polar mode thus renders the electromagnetic
response nonlocal in both space and time.

An important distinction emerges from the fact
that the induced tilt is linear in $J_m$, whereas
its contribution to the effective gauge action
is quadratic in $J_m$. To see its physical
consequence, consider interchanging the diagonal
exchange couplings $J_1$ and $J_2$ while keeping
the sublattice labels and crystal axes fixed.
This operation reverses $\lambda$. At fixed
$A_\mu$, both $\mathcal N$ and $\mathcal K_m$
are even in $\lambda$, whereas $J_m$ is odd.
Consequently,
\begin{equation}
\begin{aligned}
    \mathcal L_{\rm gauge}^{(2)}[A;-\lambda]
    &=\mathcal L_{\rm gauge}^{(2)}[A;\lambda],\\
    m_z[A;-\lambda]&=-m_z[A;\lambda].
\end{aligned}
\label{eq:parity}
\end{equation}
The quadratic gauge action is thus insensitive
to the sign of the exchange difference, whereas
the induced tilt retains this information.
This distinction is reflected in the dispersion
and polarization of the dual photon. For an
acoustic wave propagating away from the crystal
axes, interchanging the two exchange couplings
reverses the sense of precession of the N\'eel
vector without changing the frequency at a given
wave vector
[Eq.~\eqref{eq:acoustic-polarization}].

To establish how this result extends beyond the
quadratic approximation, we return to the spin
reflection $\mathsf P$ introduced in
Sec.~\ref{sec:lagrangian}. As summarized in
Table~\ref{tab:symmetry}, this reflection,
accompanied by $\lambda\to-\lambda$, reverses
the staggered tilt while leaving the net spin
density $s_z$ and the spin current $\mathbf j_z$
unchanged. In the dual description, it therefore
leaves the electromagnetic fields $b$ and
$\mathbf e$ unchanged and maps
$(\theta,\pi_\theta,\lambda)$ to
$(\pi-\theta,-\pi_\theta,-\lambda)$.
Since both $\mathbf U$ and $\mathsf M$ defined
in Sec.~\ref{sec:dual-action} are invariant under
this transformation, the full nonlinear bulk
Lagrangian satisfies
\begin{equation}
    \mathcal L_{\rm d}[A,\pi-\theta,-\pi_\theta;-\lambda]
    =\mathcal L_{\rm d}[A,\theta,\pi_\theta;\lambda].
    \label{eq:bulk-map}
\end{equation}
For a vortex, however, the staggered tilt also
determines the core polarity. The reflection
$\mathsf P$ therefore reverses the polarity $p$
while preserving the winding $q$. Upon integrating
out the polar degree of freedom, we thus obtain
a relation between the effective gauge actions
for vortices with $(\lambda,p)$ and
$(-\lambda,-p)$, with the spin configuration
at the core reflected accordingly. At fixed
core polarity, the effective gauge action need
not be even in $\lambda$. In particular, a
contribution proportional to $\lambda p$ is
allowed by this symmetry.

\subsection{Force on a vortex}
\label{sec:forces}

In deriving Maxwell's equations, we varied the gauge
field at fixed vortex trajectories. To determine the
force on a vortex, we now vary its trajectory at fixed
gauge field. For a vortex of winding $q$ moving along
$X^\mu=(ct,\mathbf R(t))$, the coupling in
Eq.~\eqref{eq:source} gives
\begin{equation}
 \mathcal S_{\rm src}=\frac{2\pi q}{c}\int A_\mu\,dX^\mu
 =2\pi q\int dt\left(-a_0+\frac{\dot{\mathbf R}}c\cdot\mathbf a\right).
\end{equation}
A variation of the trajectory with fixed endpoints
changes both the vortex velocity and the value of
$A_\mu$ along the path.
Integrating the term $A_i\delta\dot R_i$ by parts, we find
\begin{equation}
 \delta\mathcal S_{\rm src}
 =\frac{2\pi q}{c}\int dt\,\delta R_i
 (\partial_i A_\mu-\partial_\mu A_i)\dot X^\mu .
\end{equation}
The two contributions combine into the field strength
$f_{i\mu}$. Evaluating the regular external fields at
$\mathbf R(t)$ and writing $\mathbf V=\dot{\mathbf R}$,
we obtain the Lorentz force
\begin{equation}
\begin{aligned}
 \mathbf F
 &=2\pi q\left(\mathbf e+
       \frac{b}{c}\mathbf V\times\hat{\mathbf z}\right)\\
 &=2\pi q\,\hat{\mathbf z}\times
       (\mathbf j_z-s_z\mathbf V).
\end{aligned}
 \label{eq:force}
\end{equation}
The force measures the spin current relative to the
moving core. A spin current along $x$ pushes a stationary
vortex of positive winding along $y$. If the spin density
moves with the core, $\mathbf j_z=s_z\mathbf V$,
the electric and magnetic forces cancel. Only the
electric field does work on the vortex, at a rate
$2\pi q\,\mathbf V\cdot\mathbf e$.

A uniform spin density induced by a perpendicular
field gives the gyrotropic force familiar from
easy-plane antiferromagnets~\cite{Ivanov,DKT}. At
fixed winding, this force reverses with the field
and is independent of the core polarity. In a
ferromagnet, reversing the core polarity reverses
the gyrotropic force~\cite{DiT}.

\section{Equilibrium properties of vortices}
\label{sec:statics}

For a given winding, the vortex charge is the same
in both magnets. The equilibrium fields of this
charge, however, depend on the medium.

\subsection{Spin density and circulating current}
\label{sec:static-spin}

Consider an isolated vortex at zero applied field.
Although the N\'eel vector is stationary,
$D_t\mathbf m=\lambda\mathbf m\times\partial_{xy}\mathbf m$
can be finite. The sublattices can thus lower the energy
by canting even in equilibrium. From
Eq.~\eqref{eq:lagrangian} we obtain the static energy
density $\mathcal E=-\mathcal L$,
\begin{equation}
 \mathcal E=\frac{\rho_s}{2}(\nabla\mathbf m)^2+\frac K2m_z^2
 -\frac{\chi\lambda^2}{2}(\mathbf m\times\partial_{xy}\mathbf m)^2.
 \label{eq:static}
\end{equation}
At the core scale $\xi$, the ratio of the canting
energy to the exchange energy is of order
$\chi\lambda^2/(\rho_s\xi^2)=\epsilon_{\rm a}^2$.
We take $\epsilon_{\rm a}^2\ll1$. At fixed position,
winding, polarity, and phase at infinity, the vortex
profile then differs from its AFM limit $\mathbf m_0$
only at second order in $\lambda$.

The spin density, on the other hand, is linear in
$\lambda$ at fixed texture. To leading order we can
therefore evaluate it on $\mathbf m_0$. Setting $H=0$
in Eq.~\eqref{eq:constitutive}, we find
\begin{equation}
 s_z=\chi\lambda\big(
 \sin^2\theta\,m_z D_xD_y+
 \sin\theta\,\partial_{xy}\theta\big).
\end{equation}
The azimuthal twist and the curvature of the polar
angle contribute at the same order near the core.
For a unit vortex with $\theta=\theta(r)$ and
$\phi=q\beta+\phi_0$, where $q=\pm1$ and $\beta$ is
measured from the crystal $x$ axis, we have the spin quadrupole
\begin{equation}
 s_z=\frac{\chi\lambda}{2}\sin\theta
 \left(\theta''-\frac{\theta'}{r}
       +\frac{\sin(2\theta)}{2r^2}\right)\sin2\beta,
 \label{eq:quadrupole}
\end{equation}
where primes denote derivatives with respect to $r$.
To determine the sign of the spin density along each
crystal diagonal, we compare the contributions from
the twist and the curvature. For a core of positive
polarity, $\theta(r)=\theta'(0)r+O(r^3)$.
The twist term in parentheses cancels the apparent
$1/r$ singularity of the curvature term, so that
$s_z$ vanishes as $r^2$ at the center. For the AFM
profile the curvature term dominates at all $r>0$,
making the sum in parentheses negative
(Appendix~\ref{app:core-interaction}). Keeping the
twist alone would therefore reverse the sign of
the quadrupole.

For the vortex in Fig.~\ref{fig:duality}, $p=+1$ and
$J_2>J_1$. The magnetic induction $b=cs_z$ points down
along $\boldsymbol\delta_+$ and up along
$\boldsymbol\delta_-$, as indicated by the teal arrows.
Reversing the polarity interchanges the two signs,
whereas reversing the winding leaves them unchanged.
These are the actions of $\mathsf T$ and $\mathsf{PCT}$,
respectively, on stationary vortices at fixed $\lambda$
and $h=0$ (Table~\ref{tab:symmetry}).

The cancellation of the total flux is more general
than the radial approximation used in
Eq.~\eqref{eq:quadrupole}. Consider a centered vortex
that preserves the fourfold symmetry of the sample,
$\mathbf m(R_{\pi/2}\mathbf r)=R_z(q\pi/2)\mathbf m(\mathbf r)$.
Here $R_{\pi/2}$ rotates the coordinates and $R_z$
rotates the spins about the hard axis. The spin
rotation leaves $s_z$ invariant, while the spatial
rotation reverses the sign of the mixed derivative
in Eq.~\eqref{eq:spin-saddle}. Hence
\begin{equation}
\begin{aligned}
 s_z(R_{\pi/2}\mathbf r)&=-s_z(\mathbf r),\\
 \Phi_b\equiv\int d^2r\,b&=c\int d^2r\,s_z=0 .
\end{aligned}
 \label{eq:flux}
\end{equation}
The charge thus has an attached quadrupole of magnetic
flux with zero net flux. 

The circulating spin current illustrates a further
distinction between the displacement $\mathbf D$ and
the electric field $\mathbf e$ in matter.
On a circle of radius $r$ centered on the vortex,
Gauss's law gives the exact flux
\begin{equation}
 \frac{1}{2\pi}\oint d\ell\,\hat{\mathbf r}\cdot\mathbf D=q .
\end{equation}
The spin current determines $\mathbf e$, which equals
$\rho_s\sin^2\theta\,\mathbf D$ through first order
in $\lambda$. For the radial profile we thus have,
to this order,
\begin{equation}
 \frac{1}{2\pi\rho_s}\oint d\ell\,\hat{\mathbf r}\cdot\mathbf e
 =q\sin^2\theta(r).
\end{equation}
Far from the core the two normalized fluxes agree.
Near the center the in-plane component of the N\'eel
vector vanishes, suppressing the current even though
the enclosed winding stays the same.

The spin quadrupole in Eq.~\eqref{eq:quadrupole}
decays exponentially as $\theta$ approaches $\pi/2$.
The in-plane canting extends much farther. In the
planar exterior $T_\theta=0$, whereas
$T_\phi=\partial_{xy}\phi=-q\cos(2\beta)/r^2$.
Equation~\eqref{eq:spin-saddle} gives an in-plane
spin density
\begin{equation}
 \hbar S\boldsymbol\ell_*=
 \frac{\chi\lambda q}{r^2}\cos(2\beta)\,\mathbf e_\phi .
 \label{eq:inplane}
\end{equation}
Here $\mathbf e_\phi=(-\sin\phi,\cos\phi,0)$ rotates
with the local order. The in-plane canting is largest
along the crystal axes, where $s_z$ vanishes. Its
$1/r^2$ tail gives rise to an anisotropic interaction
between distant vortices, which we discuss below.

\subsection{Anisotropic interaction and core energy}
\label{sec:interaction}\label{sec:core-energy}

We now derive the interactions between altermagnetic vortices.
Since Gauss's law fixes the flux of $\mathbf D$,
we express the energy in terms of $\mathbf D$ by a
Legendre transform of the static electric action.
In the planar exterior we obtain, up to surface terms
at the cores
(Appendix~\ref{app:gauge}),
\begin{align}
 \frac12\int d^2r\,\mathbf D\cdot\mathbf e
 &=\int d^2r\left[\frac{\rho_s}{2}\mathbf v^2
 -\frac{\chi\lambda^2}{2}F[\mathbf D]^2\right],
 \label{eq:electrostatic}
\end{align}
where $\mathbf v=\hat{\mathbf z}\times\mathbf D$ and
$F[\mathbf D]=\partial_{xy}\phi$. The second term
is the energy gained by the in-plane canting in
Eq.~\eqref{eq:inplane}.

Consider two vortices separated by
$\mathbf d=\mathbf R_i-\mathbf R_j$. We match each core
to the planar exterior at a radius $r_0\gtrsim\xi$ and
assume $d\gg r_0$. In the AFM limit the displacement
is curl free in the exterior. The solution of Gauss's
law for the $i$th vortex, with
$r_i=|\mathbf r-\mathbf R_i|$, is
\begin{equation}
 \mathbf D_i=q_i\nabla\ln\frac{r_i}{r_0},\qquad
 \mathbf v_i=\hat{\mathbf z}\times\mathbf D_i .
 \label{eq:pair-fields}
\end{equation}
To see which part of the energy depends on the sample
size, we place the vortices in a disk of radius $L\gg d$.
Using $\nabla^2\ln(r_i/r_0)=2\pi\delta^{(2)}(\mathbf r-\mathbf R_i)$
and integrating by parts, we find
$\int d^2r\,\mathbf D_i\cdot\mathbf D_j
\simeq 2\pi q_iq_j\ln(L/d)$ for $i\ne j$.
Adding the self-energies gives, for a collection of
vortices with pair separations $d_{ij}$,
\begin{equation}
 E_{\rm ext}^{(0)} =\pi\rho_s\bigg(\sum_i q_i\bigg)^2\ln\frac{L}{r_0}
 -2\pi\rho_s\sum_{i<j}q_iq_j\ln\frac{d_{ij}}{r_0}.
\end{equation}
Only the total winding enters the term that diverges
with $L$. For a vortex-antivortex pair the two $1/r$
fields cancel at $r\gg d$, leaving a dipolar field of
order $d/r^2$. More generally, a finite collection of
vortices has finite energy in an infinite film only
when $\sum_iq_i=0$.

The AFM phase minimizes the planar energy at fixed
positions and windings. Its readjustment therefore
does not contribute to the energy at order $\lambda^2$.
To this order we need only evaluate the curvature
term in Eq.~\eqref{eq:electrostatic} on the AFM solution.
The cross term in $F[\mathbf D_i+\mathbf D_j]^2$ gives
\begin{equation}
 \delta U_{ij}=-\chi\lambda^2\int d^2r\,
      F[\mathbf D_i]F[\mathbf D_j].
 \label{eq:pair-cross}
\end{equation}
For a single vortex,
$F[\mathbf D_i]=(q_i/2)(\partial_x^2-\partial_y^2)\ln(r_i/r_0)$.
We use a circular cutoff at each core, equivalent to
taking the principal value at leading order in $r_0/d$.
The Fourier transform of the logarithm is
$-2\pi e^{-i\mathbf k\cdot\mathbf R_i}/k^2$ for
$\mathbf k\ne0$. Thus
\begin{equation}
 \thinmuskip=1.5mu \medmuskip=2mu \thickmuskip=3mu
 \int\! d^2r\,F[\mathbf D_i]F[\mathbf D_j]
 =\pi^2 q_i q_j\!\int\!\tfrac{d^2k}{(2\pi)^2}
 e^{i\mathbf k\cdot\mathbf d}\frac{(k_x^2-k_y^2)^2}{k^4}.
 \label{eq:pair-convolution}
\end{equation}
Each vortex contributes a factor $\cos2\varphi$, where
$\varphi$ is the angle of $\mathbf k$ from the $x$ axis.
Their product is $(1+\cos4\varphi)/2$. The constant
part gives a contact term, leaving only the fourth
harmonic for separated vortices.

To obtain its radial dependence, we write
$G_4(\mathbf d)=(d^2/8\pi)\ln(d/r_0)$, so that
$\nabla^4G_4=\delta^{(2)}(\mathbf d)$. The numerator in
Eq.~\eqref{eq:pair-convolution} amounts to applying $\partial_x^2-\partial_y^2$ twice to $G_4$,
with derivatives taken with respect to $\mathbf d$.
Denoting the angle of $\mathbf d$ from the $x$ axis
by $\alpha_d$, we find for $d>0$
\begin{equation}
\begin{aligned}
 (\partial_x^2-\partial_y^2)G_4&=\frac{\cos2\alpha_d}{4\pi},\\
 (\partial_x^2-\partial_y^2)^2G_4&=\frac{\cos4\alpha_d}{\pi d^2}.
\end{aligned}
 \label{eq:kernel}
\end{equation}
Combining the logarithmic and canting contributions
gives the planar interaction through order $\lambda^2$,
\begin{equation}
 U_{ij}=-2\pi\rho_s q_iq_j\ln\frac{d}{r_0}
 -A q_iq_j\frac{\cos4\alpha_d}{d^2},
 \label{eq:interaction}
\end{equation}
where $A=\pi\chi\lambda^2=2\pi S^2a^2\Delta^2/J$.
For a unit vortex-antivortex pair, the logarithmic
term gives the attractive force
$-2\pi\rho_s\mathbf d/d^2$ on vortex $i$, in agreement
with Eq.~\eqref{eq:force}. At a given separation,
canting favors a diagonal pair over an axial pair
by $2A/d^2$.

Canting also lowers the energy of an individual vortex.
To separate this finite contribution from the logarithm,
we define the classical core energy at the matching
radius $r_0$ in terms of the energy $E_1(L)$ of a
unit vortex in a disk of radius $L$,
\begin{equation}
 \mu_{\rm cl}(r_0)=\lim_{L\to\infty}
 \left[E_1(L)-\pi\rho_s\ln(L/r_0)\right].
 \label{eq:core-energy}
\end{equation}
Changing $r_0$ transfers energy between the core and
the exterior. For a neutral unit pair the combination
$2\mu_{\rm cl}(r_0)+2\pi\rho_s\ln(d/r_0)$ is independent
of this choice. At fixed $r_0$ the stationarity of
the AFM profile again allows us to evaluate the
canting energy on $\mathbf m_0$. We obtain
(Appendix~\ref{app:core-interaction})
\begin{equation}
 \delta\mu_{\rm cl}=-\frac{\chi\lambda^2}{2\xi^2} C_{\rm c},
 \qquad C_{\rm c}>0 .
 \label{eq:core-shift}
\end{equation}
The coefficient $C_{\rm c}$ is an integral of the
squared transverse curvature [Eq.~\eqref{eq:core-integral}].
The energy gain is the same for either polarity and
either sign of $\Delta$.

\subsection{Berezinskii-Kosterlitz-Thouless transition}
\label{sec:coulomb-gas}\label{sec:bkt}

In the planar exchange model, canting favors
vortex-antivortex pairs aligned along the crystal
diagonals. The angle $\alpha_d$ specifies the
orientation of the pair in real space and is unchanged
by a uniform spin rotation about the hard axis.
The fourfold interaction thus preserves the continuous
spin symmetry. To assess its effect on the BKT
transition, we examine how bound pairs screen the
logarithmic interaction.

We describe the vortices as a dilute neutral Coulomb
gas~\cite{KT} at a matching length $r_0$ large compared
with both $\xi$ and $\hbar c/(2\pi k_{\rm B}T)$.
Let $\rho(\ell)$ be the stiffness at scale
$r_\ell=r_0e^\ell$, $\mathcal K(\ell)=\rho(\ell)/(k_{\rm B}T)$,
and $y(\ell)$ the fugacity per winding sign. For unit
vortices with equilibrated polarities and equal
fugacities of the two windings, the initial fugacity
is $y_0=\sum_{p=\pm1}\exp[-F_{{\rm c},p}/(k_{\rm B}T)]$,
where $F_{{\rm c},p}$ is the core free energy.

For a pair in a shell of radius $r_\ell$, the fourfold
interaction multiplies the statistical weight by
$\exp[-g_4(\ell)\cos4\alpha_d]$, where
$g_4(\ell)=A/(k_{\rm B}T r_\ell^2)$ decays as
$e^{-2\ell}$ at tree level. We take $y_0\ll1$ and
$g_4(0)\ll1$. The polarizability of the pair is
proportional to $\hat d_i\hat d_j$, with
$\hat{\mathbf d}=\mathbf d/d$. It contains only the
zeroth and second harmonics. The term linear in
$g_4$ thus drops out of the screening because
\begin{equation}
 \int_0^{2\pi} d\alpha_d\,\hat d_i\hat d_j\cos4\alpha_d=0 .
\end{equation}
We therefore recover the leading renormalization group equations for the dilute Coulomb gas~\cite{Kosterlitz},
\begin{equation}
 \frac{d\mathcal K^{-1}}{d\ell}=4\pi^3y^2,\qquad
 \frac{dy}{d\ell}=(2-\pi\mathcal K)y.
 \label{eq:flow}
\end{equation}
At the transition $\mathcal K\to2/\pi$ and $y\to0$.
The large-distance stiffness
$\rho_R=\lim_{\ell\to\infty}\rho(\ell)$ therefore
exhibits the universal jump~\cite{NK},
\begin{equation}
 \rho_R(T_{\rm BKT}^-)=\frac{2k_{\rm B}T_{\rm BKT}}{\pi}.
 \label{eq:jump}
\end{equation}
The fourfold interaction leaves the BKT universality
class unchanged in this regime. The transition
temperature can nevertheless shift. A lower core
energy increases the fugacity at fixed core entropy
and enhances screening, tending to lower $T_{\rm BKT}$.
The exchange difference can also affect the stiffness
at the matching scale and the core entropy. The sign
of the shift cannot be inferred from the classical
core energy alone.

\section{Nonlinear magnetoelectric response of the dual medium}
\label{sec:medium}

In a uniformly ordered altermagnet, a weak magnetic
field along the hard axis cants the two sublattices
and induces a net spin density $s_z$ while the N\'eel
vector remains in the easy plane. Outside a vortex
core, the same field also induces a quadrupolar tilt
$m_z$ of the N\'eel vector. We now show how the spin
current circulating around the vortex in equilibrium
gives rise to this additional response.

\subsection{The equilibrium field of a vortex}
\label{sec:background}

The net spin density can drive the staggered tilt in
two ways. The first is the mixing of the bulk modes
in Sec.~\ref{sec:gauge-action}. It requires a spatially
varying spin density or a time-dependent spin current
[Eq.~\eqref{eq:tilt-source}]. The second is the local
interaction $\mathcal U_{\rm me}=-\lambda m_zs_zD_xD_y$
in Eq.~\eqref{eq:U}. All
four factors fluctuate about zero in the uniform
planar state. A vortex supplies two of them in
equilibrium.

To zeroth order in $\lambda$, the displacement outside
the core is $\mathbf D_0=q\hat{\mathbf r}/r$, so that
$D_{0x}D_{0y}=q^2\sin2\beta/(2r^2)$. Expanding about
this planar vortex, we obtain
\begin{equation}
 \delta\mathcal U_{\rm me}^{(2)}
 =-\frac{\lambda q^2}{2r^2}\sin2\beta\,
    \delta s_z\,\delta m_z .
 \label{eq:background}
\end{equation}
The quartic interaction has become bilinear in the
fluctuations of the net and staggered spins. In the
dual Lagrangian the same coupling follows from
Eq.~\eqref{eq:nonlinear-field} with
$\mathbf e_0=\rho_s\mathbf D_0$ and $b=cs_z$.
The charge itself supplies the electric field needed
for the magnetoelectric response. Even a uniform
increment in $s_z$ now exerts opposite torques along
the two crystal diagonals.

\begin{figure*}[t]
\centering
\includegraphics[width=0.86\textwidth]{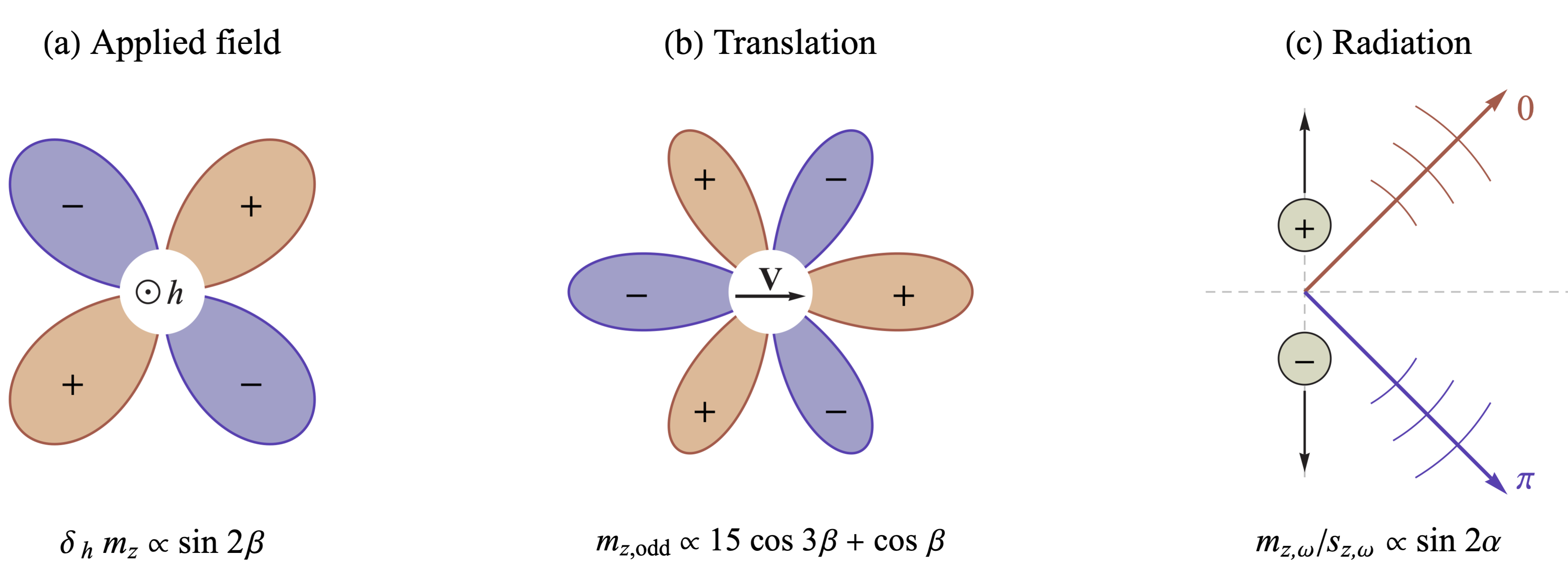}
\caption{Staggered response for $\lambda>0$.
(a)~Field-odd tilt of a stationary unit vortex for
$h>0$. (b)~Velocity-odd tilt of a vortex of winding
$q=+1$ moving along $x$. In (a) and (b) the lobes
show the angular dependence at a fixed distance
outside the core. Their radial extent gives the
magnitude on a separate scale in each panel.
Peach and lavender indicate positive and negative
tilt, respectively. (c)~A vortex-antivortex pair
oscillating along $y$. The signs in the circles
denote the windings and the vertical arrows the
instantaneous velocities. The two diagonal rays
carry equal power to leading order. The labels $0$
and $\pi$ give the phase of $m_{z,\omega}$ relative
to $s_{z,\omega}$.}
\label{fig:overview}
\end{figure*}

The two couplings can be distinguished by comparing a
vortex in a uniform field with a moving vortex at zero
field [Fig.~\ref{fig:overview}(a) and (b)]. We return
to the polarization of the radiated wave in panel (c)
in Sec.~\ref{sec:polarization}.

We first use symmetry to determine how the tilt
transforms under reversal of the winding or the
core polarity.
Let $M_{p,q}(\lambda,h,\mathbf V)$ denote $m_z$ at a
fixed position relative to a stationary or steadily
translating vortex. Combining the operations
in Table~\ref{tab:symmetry}, we obtain the following
relations from $\mathsf{PT}$, $\mathsf{PCT}$, and
$\mathsf T$, respectively,
\(\begin{aligned}
 M_{p,q}(-\lambda,h,\mathbf V)
 &=M_{p,q}(\lambda,-h,-\mathbf V),\\
 M_{p,-q}(\lambda,h,\mathbf V)
 &=M_{p,q}(\lambda,h,-\mathbf V),\\
 M_{-p,q}(\lambda,h,\mathbf V)
 &=-M_{p,q}(\lambda,-h,-\mathbf V).
 \label{eq:parity-vortex}
\end{aligned}\)
These relations hold without expanding in $\lambda$.
We compare solutions of the conservative theory whose
core and far-field spin configurations are related by
the same transformations. A global spin rotation can
restore a common in-plane reference direction. Since
time reversal interchanges outgoing and incoming waves,
the relations need not hold for a prescribed outgoing
wave.

For a stationary vortex the tilt odd in $h$ is even
in $q$. At zero field the tilt odd in $\mathbf V$ is
odd in $q$. A field cants the spins in the same
direction for either winding, whereas the precession
at a fixed point reverses when the winding of a moving
vortex is reversed. Both responses are even in $p$
and odd in $\lambda$. They vanish in the AFM limit.

\subsection{Staggered tilt induced by a perpendicular field}
\label{sec:field}

We first apply a uniform field $h$ along the hard
axis [Fig.~\ref{fig:overview}(a)]. Equation~\eqref{eq:covariant}
shows that $h$ shifts the phase rate in the kinetic
energy from $w$ to $w+h$. Changing the integration
variable to $w+h$ in the parent action adds $hs_z=hb/c$
to $\mathcal L_{\rm d}$ through the term $-s_zw$.
The constitutive relation for $H$ in
Eq.~\eqref{eq:constitutive} acquires a term $-h/c$,
while $cH$ still measures the physical phase rate
$\dot\phi$. For the uniform twist of Eq.~\eqref{eq:U},
for example,
\begin{equation}
 H=\frac{\dot\phi}{c}=\frac{\partial}{\partial b}
       \left(\mathcal U-\frac{h}{c}b\right).
\end{equation}
We assume $h^2\ll\Omega^2$ and $\epsilon_{\rm a}^2\ll1$.
The magnet can exchange spin with its environment
during preparation, so that the spin density can
relax to its equilibrium value. The phase is then
stationary, $H=0$, even at finite $h$. Far from
the vortex the twist vanishes and $s_z^\infty=\chi h$.

To see which coupling drives the tilt in the nonuniform
texture, we return to Eq.~\eqref{eq:spin-saddle}, which
retains the full curvature of the N\'eel vector.
Eliminating the canting projects $h\hat{\mathbf z}-\lambda\partial_{xy}\mathbf m$
onto the plane perpendicular to $\mathbf m$.
The resulting static energy contains the cross term
\begin{equation}
 \mathcal E_{\lambda h}=\chi\lambda h
 \big(\partial_{xy}m_z+m_z\,\partial_x\mathbf m\cdot\partial_y\mathbf m\big),
\end{equation}
where we used $\mathbf m\cdot\partial_{xy}\mathbf m
=-\partial_x\mathbf m\cdot\partial_y\mathbf m$.
For uniform $h$ the first term integrates to a surface
term and exerts no bulk torque. In the planar exterior
the second reduces, to first order in the tilt, to
$-\lambda s_z^\infty m_zD_xD_y$. A uniform field
therefore isolates the coupling to the equilibrium
twist.

Reversing the field separates the induced tilt from
the static core profile. We define
$\delta_h f=[f(h)-f(-h)]/2$ at fixed position, winding,
and polarity. Expanding the energy to second order
in the tilt and keeping the response linear in
$\lambda h$, we obtain
\begin{equation}
 \left[K-\rho_s\left(\nabla^2+\frac{q^2}{r^2}\right)\right]\delta_h m_z
 =\lambda s_z^\infty D_xD_y .
\end{equation}
At distances $\xi\ll r\ll d$, where $d$ is the
distance to the nearest other vortex, the exchange
terms on the left are smaller than the anisotropy
term by order $(\xi/r)^2$. Using $K=\chi\Omega^2$
and $\mathbf D=q\hat{\mathbf r}/r$, we find
\begin{equation}
 \delta_h m_z\simeq
 \frac{\lambda h q^2}{2\Omega^2r^2}\sin2\beta .
 \label{eq:h-tilt}
\end{equation}

The tilt decays algebraically despite the gap $\Omega$
of the polar mode. Far from the core, the coupling
of the field-induced spin density to the equilibrium
twist produces a torque proportional to
$D_xD_y\propto1/r^2$. The tilt follows the same power
law because the easy-plane anisotropy balances this
torque locally.

The two quadrupoles of a stationary vortex can be
distinguished by reversing the polarity. The zero-field
quadrupole of the net spin $s_z$ is concentrated near
the core and reverses with $p$. The field-odd
quadrupole of the staggered spin $m_z$ extends far
beyond the core and is unchanged under $p\to-p$.

\subsection{Staggered tilt induced by translation}
\label{sec:moving-vortex}

A moving vortex generates its own spin density even
at $h=0$. As the core passes a fixed point in the film,
the N\'eel vector there rotates in the easy plane.
The sense of rotation is opposite on the two sides of
the path. The resulting spin density is dipolar, so
both the spatial variation of $s_z$ and its coupling
to the equilibrium twist can drive the tilt.

Consider a unit vortex translating steadily with
$\mathbf V=V\hat{\mathbf x}$ and $V^2\ll c^2$.
We take it to be part of a neutral pair of separation
$d$ and work in the annulus $\xi\ll r\ll d$ about
its center. To leading order the phase gradient and
angular velocity are
\begin{equation}
 \mathbf v\simeq\frac{q}{r}\hat{\boldsymbol\beta},\qquad
 w=-\mathbf V\cdot\mathbf v\simeq\frac{qV}{r}\sin\beta .
 \label{eq:motion}
\end{equation}
For any observable $f$, we define
$f_{\rm odd}=[f(\mathbf V)-f(-\mathbf V)]/2$
at the same position relative to the core and at
fixed $p$ and $q$. Both the AFM and the altermagnet
have $s_{z,\mathrm{odd}}\simeq\chi w$ to leading
order. We seek the accompanying staggered tilt
$m_{z,\mathrm{odd}}$ to order $\lambda V$.

Even for arbitrarily slow motion the phase gradient
remains finite at fixed $r$. We therefore expand
in $m_z$ while retaining the twist. In the planar
exterior $T_\theta\simeq-\partial_{xy}m_z-m_zv_xv_y$
and $T_\phi\simeq\partial_{xy}\phi$. The part of
Eq.~\eqref{eq:lagrangian} linear in the tilt becomes
\begin{equation}
 \frac{\mathcal L_{\rm mix}}{\chi}
 =\lambda\big[\dot m_z\,\partial_{xy}\phi
          -w(\partial_{xy}m_z+m_z v_xv_y)\big].
 \label{eq:mixing}
\end{equation}
Away from the core, $\partial_t\partial_{xy}\phi
=\partial_{xy}w$. Upon variation with respect to $m_z$,
the terms containing $\dot m_z$ and $\partial_{xy}m_z$
therefore give equal contributions. The twist also
reduces the restoring force, since tilting the order
out of the plane lowers the exchange energy
$\rho_s(1-m_z^2)\mathbf v^2/2$. Together these terms give
\begin{align}
 [\Omega^2-c^2\nabla^2-c^2\mathbf v^2]m_{z,\mathrm{odd}}
 =-\lambda(2\partial_{xy}w+w v_xv_y).
 \label{eq:moving-source}
\end{align}
Here we used $\partial_t=-\mathbf V\cdot\nabla$
for steady motion. Both $\partial_t^2m_{z,\mathrm{odd}}$
and $w^2m_{z,\mathrm{odd}}$ are of higher order in $V$.

The dual theory identifies the origin of each source
on the right. The first follows from the bulk mode
mixing in Eq.~\eqref{eq:tilt-source}. To evaluate
$J_m$ to first order in $\lambda$, we use the planar
Maxwell equations away from the core. They give
$\dot{\mathbf e}=-c\hat{\mathbf z}\times\nabla b$
and hence $\partial_t F[\mathbf e]=c\partial_{xy}b$.
The time variation of the spin current and the spatial
variation of the spin density then contribute equally,
giving $J_m=-(2\lambda/c)\partial_{xy}b$.

The second source is the torque due to the same
local interaction that drives the field response
[Eq.~\eqref{eq:background}]. Although
$\mathcal U_{\rm me}$ vanishes at $m_z=0$, its
derivative with respect to $m_z$ remains finite.
With $b=\rho_s H$ and $\mathbf e=\rho_s\mathbf D$
to zeroth order in $\lambda$, the two sources give
\begin{equation}
 \frac{1}{\chi}\left(J_m+\frac{\lambda b}{c\rho_s^2}e_x e_y\right)
 =-\lambda c\left(2\partial_{xy}H-H D_xD_y\right).
\end{equation}
Since $H=w/c$ and $D_xD_y=-v_xv_y$, we recover
Eq.~\eqref{eq:moving-source}. Each factor of the
equilibrium displacement supplies one power of
$1/r$, just as a spatial derivative does. With
$H\sim V/(cr)$, both sources therefore scale as
$\lambda V/r^3$.

\subsection{Angular harmonics and crystal symmetry}
\label{sec:harmonics}

We now resolve the tilt into angular harmonics to
separate the contributions of bulk mode mixing and
the equilibrium twist.
For a unit vortex moving along $x$,
Eq.~\eqref{eq:motion} gives
$\partial_{xy}w=-2qV\cos3\beta/r^3$ and
$v_xv_y=-\sin2\beta/(2r^2)$.
Bulk mode mixing thus produces only the third
harmonic. The local magnetoelectric coupling
multiplies the dipolar spin density $\chi w$ by
the quadrupolar factor $v_xv_y$ of the equilibrium
twist. Since $2\sin\beta\sin2\beta
=\cos\beta-\cos3\beta$, this coupling generates
a first harmonic and reduces the amplitude of
the third.

In units of $\lambda qV/(4r^3)$, the two sources
are $16\cos3\beta$ and $\cos\beta-\cos3\beta$,
respectively. At $r\gg\xi$, the easy-plane
anisotropy balances their sum, giving
[Fig.~\ref{fig:overview}(b)]
\begin{equation}
    m_{z,\mathrm{odd}}\simeq
    \frac{\lambda qV}{4\Omega^2r^3}
    \left(15\cos3\beta+\cos\beta\right).
    \label{eq:tail}
\end{equation}
The tilt is of order $\epsilon_{\rm a}(V/c)(\xi/r)^3$
and reverses sign with $q$, as required by
Eq.~\eqref{eq:parity-vortex}.

The first harmonic thus arises entirely from the
quartic interaction. We can also isolate the two
mechanisms by comparing the tilt along two
directions. Along the direction of motion
($\beta=0$), the spin density $\chi w$ vanishes
but its mixed derivative remains finite. The tilt
is maximal in magnitude and arises entirely from
bulk mode mixing. At $\beta=\pi/6$, by contrast,
$\partial_{xy}w$ vanishes, leaving only the
contribution from the local magnetoelectric
coupling to leading order.

For motion at an angle $\gamma$ to the $x$ axis,
$w=qV\sin(\beta-\gamma)/r$. Substituting this
expression into Eq.~\eqref{eq:moving-source}
replaces the angular factor in Eq.~\eqref{eq:tail}
by $15\cos(3\beta-\gamma)+\cos(\beta+\gamma)$.
Rotating the velocity by $\gamma$ thus rotates
the first harmonic by $-\gamma$ and the third
by $\gamma/3$.
The $d_{xy}$ crystal symmetry alone does not fix
the relative amplitudes of the two harmonics.
The ratio in Eq.~\eqref{eq:tail} follows
because both couplings in Eq.~\eqref{eq:mixing}
originate from the same spin-rotation-invariant
exchange term [Eq.~\eqref{eq:invariant}].
If we require the exchange to be invariant only
under spin rotations about $\hat{\mathbf z}$,
we can add an independent interaction at $h=0$,
\begin{equation}
    \delta\mathcal L=-\chi\eta\,m_z
    [\hat{\mathbf z}\cdot(\mathbf m\times\dot{\mathbf m})]\,
    (\partial_x\mathbf m\cdot\partial_y\mathbf m),
\end{equation}
where $\eta$ transforms in the same way as
$\lambda$ under the operations in
Table~\ref{tab:symmetry}.

This interaction is quartic in fluctuations about
uniform in-plane order and leaves the linear
spin-wave spectrum unchanged. Outside the vortex
core, it contributes $-\chi\eta m_z wv_xv_y$ to
first order in $m_z$. It therefore replaces
$\lambda$ by $\lambda+\eta$ only in the local
coupling in Eq.~\eqref{eq:moving-source}.
For motion along $x$, we find to first order
in $\lambda$ and $\eta$
\begin{equation}
    m_{z,\mathrm{odd}}\simeq\frac{qV}{4\Omega^2r^3}
    \big[(\lambda+\eta)\cos\beta
    +(15\lambda-\eta)\cos3\beta\big].
\end{equation}
For $\eta=-\lambda\ne0$, the first harmonic
vanishes to this order even though the bulk
modes remain mixed. The angular pattern of the
tilt around a moving vortex can therefore
distinguish magnets with identical linear
spin-wave spectra. In what follows, we return
to the exchange model with $\eta=0$.

\section{Vortex dynamics and radiation}
\label{sec:dynamics}\label{sec:emission}

Steady motion stores energy in the spin density around
a vortex. When the separation of a vortex-antivortex
pair oscillates, the moving cores can also transfer
energy to propagating spin waves. We use the dual
magnetic field to calculate both effects.

\subsection{Vortex inertia}
\label{sec:inertia}

The mass inferred from the motion of a ferromagnetic
skyrmion can depend on the drive~\cite{Schutte} and
on the definition of its center~\cite{Wu,Sorn}.
Here we define the vortex mass through the kinetic
energy of a steadily translating texture.

For slow translation the kinetic energy density in
the planar exterior is $\chi w^2/2=b^2/(2\rho_s)$
to leading order. Since $w$ falls off as $1/r$,
every annulus between $r$ and $2r$ contributes the
same kinetic energy. Substituting Eq.~\eqref{eq:motion}
into $\chi w^2/2$ and integrating over $r_0<r<L$ gives an energy $M_{\rm ext}V^2/2$ with
\begin{equation}
 M_{\rm ext}=\pi\chi q^2\ln(L/r_0).
 \label{eq:inertia}
\end{equation}
For unit winding we recover the logarithmic contribution
to the vortex mass in an ordinary easy-plane
AFM~\cite{DKT}. In the long-wavelength theory the
texture follows a steadily moving vortex without
radiating for $V\ll c$. When a neutral pair
translates rigidly, the two $1/r$ tails cancel beyond
the separation $d$, setting the outer scale $L\sim d$.

The magnetic energy of the dual gauge field already
accounts for this part of the inertia. To avoid
counting it twice, we include only the mass $M_0(r_0)$
of the inner region in the core action~\cite{Arovas}.
After eliminating the gauge field, the effective mass
$M_{\rm eff}=M_0(r_0)+M_{\rm ext}$ must be independent
of the matching radius. Thus $dM_0/d\ln r_0=\pi\chi q^2$
to logarithmic accuracy.

\subsection{Radiation from a vortex pair}
\label{sec:radiation}

A driven vortex core in a ferromagnetic film can
emit coherent spin waves~\cite{Dieterle}. Simulations
of a polar-core vortex in a trapped spin-1 Bose-Einstein
condensate show both emission and reabsorption of
spin waves~\cite{Polar}. For a vortex-antivortex pair,
we must account for the interference of the waves
emitted by the two cores.

When the pair translates rigidly, the vortices have
opposite windings and equal velocities. Their integrated
winding currents cancel. If the separation oscillates
at a fixed center, the velocities are opposite as well,
and the currents add. A neutral pair can thus radiate
as an oscillating electric dipole in the dual theory.

We prescribe the trajectories
$\mathbf R_\pm(t)=\pm\mathbf d(t)/2$ of vortices with
$q_\pm=\pm1$ and fixed core polarities, where
\begin{equation}
 \mathbf d(t)=\mathbf d_0+\operatorname{Re}
       [\mathbf d_\omega e^{-i\omega t}],\qquad
 \mathbf d_\omega^\dagger\mathbf d_\omega\ll d_0^2.
 \label{eq:drive}
\end{equation}
Here $\mathbf d_0$ is the mean separation vector
maintained by an external drive, $d_0=|\mathbf d_0|$,
and $\mathbf d_\omega$ is the complex amplitude of the
relative displacement. We take $\omega>0$ and
$\xi\ll d_0\ll k^{-1}$, with $k=\omega/c$. The cores
are well separated, while the wavelength is much
larger than the pair separation. We calculate the
radiation due to the winding current, excluding direct
excitation of spin waves by the drive or by independent
core modes.

Each vortex contributes
$q_\pm\dot{\mathbf R}_\pm=\dot{\mathbf d}/2$ to the
integrated current. Expanding Eq.~\eqref{eq:charges}
to first order in $\mathbf d_\omega$ and using the
spatial Fourier kernel $e^{-i\mathbf p\cdot\mathbf r}$,
we find
\begin{equation}
 j_{{\rm v},\omega}^\mu(\mathbf p)
 =-i(c\,\mathbf p\cdot\mathbf d_\omega,\omega\mathbf d_\omega)
 \cos(\mathbf p\cdot\mathbf d_0/2).
\end{equation}
The amplitudes obey winding conservation,
$\omega\rho_{{\rm v},\omega}
=\mathbf p\cdot\mathbf j_{{\rm v},\omega}$.
At $\mathbf p=0$ the total winding vanishes and
the integrated winding current is $-i\omega\mathbf d_\omega$.

To determine the radiated spin density $s_{z,\omega}$,
we solve for the magnetic induction $b_\omega=cs_{z,\omega}$.
To leading order in $\lambda$ we can set
$\mathbf e=\rho_s\mathbf D$ and $b=\rho_s H$ in the
planar exterior. Taking the curl of the last equation
in Eq.~\eqref{eq:maxwell} and using Faraday's law gives
\begin{equation}
 (\nabla^2+k^2)b_\omega
 =-\frac{2\pi\rho_s}{c}(\nabla\times\mathbf j_{{\rm v},\omega})_z.
 \label{eq:helmholtz}
\end{equation}
For the time dependence $e^{-i\omega t}$ the outgoing
Green function is $G_k(r)=iH_0^{(1)}(kr)/4$, with
$(\nabla^2+k^2)G_k=-\delta^{(2)}(\mathbf r)$.
Let $\mathbf n=(\cos\alpha,\sin\alpha)$ denote the
observation direction and
$\mathbf t=\hat{\mathbf z}\times\mathbf n$ the
transverse unit vector. In the far field $kr\gg1$,
the curl selects the transverse component of the
current at $\mathbf p=k\mathbf n$. Using the
large-distance form of the Hankel function, we obtain
\(\begin{aligned}
 b_\omega(\mathbf r)
 &\simeq \frac{2\pi\rho_s}{c}ikG_k(r)\,
    \mathbf t\cdot\mathbf j_{{\rm v},\omega}(k\mathbf n)\\
 &\simeq 2\pi\rho_s k^2\frac{e^{i(kr+\pi/4)}}{\sqrt{8\pi kr}}\,
     \mathbf t\cdot\mathbf d_\omega ,
\end{aligned}\)
where we used $kd_0\ll1$ in the last step.

To relate the amplitude to the emitted power, we
multiply Faraday's law by $cb/\rho_s$ and take the
scalar product of the last equation in
Eq.~\eqref{eq:maxwell} with $\mathbf e$. Adding the
two equations gives the energy current and its
continuity equation,
\(\begin{aligned}
 &J_E^\mu=\frac{c}{\rho_s}\left(\frac{\mathbf e^2+b^2}{2},
       -b\,\hat{\mathbf z}\times\mathbf e\right),\\
 &\partial_\mu J_E^\mu=-2\pi\mathbf j_{\rm v}\cdot\mathbf e .
\end{aligned}\)
The field loses precisely the power delivered to the
vortices by the regular electric field at their cores
[Eq.~\eqref{eq:force}]. In the radiation zone
$\partial_\mu J_E^\mu=0$. For an outgoing wave,
$\mathbf e_\omega\simeq\mathbf t b_\omega$. The mean
power crossing an arc of length $r\,d\alpha$ is thus
$cr|b_\omega|^2d\alpha/(2\rho_s)$, where the factor
$1/2$ comes from averaging over a period. The increase
in arc length compensates for the $1/r$ decrease of
the intensity. Using
$\int_0^{2\pi}t_i t_j\,d\alpha=\pi\delta_{ij}$, we find
\begin{equation}
\begin{aligned}
 &\frac{d\overline P}{d\alpha}
 =\frac{\pi\chi\omega^3}{4}|\mathbf t\cdot\mathbf d_\omega|^2,\\
  & P=\frac{\pi^2\chi\omega^3}{4}
             \mathbf d_\omega^\dagger\mathbf d_\omega .
\end{aligned}
 \label{eq:power}
\end{equation}
For linear oscillations the pair radiates most
strongly perpendicular to its axis of motion.
At fixed $\chi$ and prescribed trajectories the
leading power is the same as in the reference AFM.

\begin{table*}[t]
\caption{How the net spin density drives the staggered
tilt in the exchange model of Eq.~\eqref{eq:lagrangian}.
The three responses share the signed coefficient
$\lambda/K$, with $K=\chi\Omega^2$. We keep the crystal
axes and sublattice labels fixed. In the first two
rows $q=\pm1$, $\xi\ll r\ll d$, and $\beta$ is the
azimuth about the vortex. In the last row $\alpha$
is the propagation angle of an acoustic wave with
$k\xi\ll1$ and nonzero intensity.}
\label{tab:responses}
\begin{ruledtabular}
\begin{tabular}{llcl}
Source & Net spin density & Staggered response & Mechanism\\
\hline
\noalign{\vskip 4pt}
Perpendicular field & $s_z^\infty=\chi h$
& $\displaystyle\delta_h m_z\simeq\frac{\lambda}{K}\frac{s_z^\infty}{2r^2}\sin2\beta$
& Equilibrium twist\\[6pt]
Translation along $x$ & $\displaystyle s_{z,\mathrm{odd}}\simeq\frac{\chi qV}{r}\sin\beta$
& $\displaystyle m_{z,\mathrm{odd}}\simeq\frac{\lambda}{K}\frac{\chi qV}{4r^3}(\cos\beta+15\cos3\beta)$
& Twist and mode mixing\\[6pt]
Oscillating pair & Outgoing $s_{z,\omega}$
& $\displaystyle\frac{m_{z,\omega}}{s_{z,\omega}}\simeq\frac{\lambda}{K}k^2\sin2\alpha$
& Bulk mode mixing\\[3pt]
\end{tabular}
\end{ruledtabular}
\end{table*}

\subsection{Polarization of the emitted waves}
\label{sec:polarization}

The polarization of the emitted wave reveals the sign
of the exchange difference. To see this, we consider
a pair oscillating along $y$ [Fig.~\ref{fig:overview}(c)].
The power per unit angle is proportional to
$\cos^2\alpha$, so the two diagonals $\alpha=\pm\pi/4$
receive equal power to leading order. We compare the
phase of the staggered tilt relative to the net spin
density along these two directions. Table~\ref{tab:responses}
summarizes this comparison alongside the two
responses found in Sec.~\ref{sec:medium}.

Directional propagation in a checkerboard altermagnet
has also been studied for a localized spin
excitation~\cite{wave}. Here the source is the
oscillating winding dipole. Its equilibrium displacement
falls off as $d_0/r^2$, so the coefficient of the
local coupling in Eq.~\eqref{eq:background} falls off
as $d_0^2/r^4$. Far from the pair the polarization
is therefore set by the bulk modes. For $\omega\ll\Omega$
only the acoustic mode propagates.

For propagation away from the crystal axes,
$m_{z,\omega}$ and $\phi_\omega$ differ in phase by
$\pi/2$ [Eq.~\eqref{eq:acoustic-polarization}].
The net spin density is proportional to $\dot\phi$
to leading order. Taking the time derivative introduces
another factor of $-i$ for our convention
$e^{-i\omega t}$. Indeed, Eq.~\eqref{eq:momenta} gives $s_{z,\omega}=\chi(-i\omega\phi_\omega+d_{\mathbf k}m_{z,\omega}).$
Eliminating $\phi_\omega$ with the acoustic eigenvector
at $\omega=\omega_-(\mathbf k)$ gives the real ratio
\begin{equation}
 \frac{m_{z,\omega}}{s_{z,\omega}}=
 \frac{2d_{\mathbf k}}{\chi(X_-+\Omega^2+2d_{\mathbf k}^2)} .
\end{equation}
The staggered tilt travels with the acoustic wave even
far below the gap of the polar mode. Both amplitudes
carry the same radial factor $e^{ikr}/\sqrt r$ to
leading order. For $k\xi\ll1$ and $(\lambda k/c)^2\ll1$
we can set $\mathbf k\simeq(\omega/c)\mathbf n$ and
neglect $X_-$ and $2d_{\mathbf k}^2$ compared with
$\Omega^2$. In directions of nonzero intensity we thus find
\begin{equation}
 \frac{m_{z,\omega}}{s_{z,\omega}}\simeq
 \frac{2\lambda k_xk_y}{K}
 =\frac{\lambda k^2}{K}\sin2\alpha .
 \label{eq:polarization}
\end{equation}
For $\lambda>0$ the net and staggered spins oscillate
in phase along $\alpha=\pi/4$ and out of phase by
$\pi$ along $\alpha=-\pi/4$. Interchanging the
diagonal exchange couplings interchanges the two
phases. The relative phase thus reveals the sign of
$\lambda$ that is absent from the leading radiated
power.

\section{Discussion and conclusions}
\label{sec:discussion}

We have developed a nonlinear dual electrodynamics
of vortices in a two-dimensional easy-plane $d$-wave
altermagnet. In this formulation, the winding of
the N\'eel vector determines the electric charge
of a vortex, while the net spin density and spin
current map onto the magnetic induction and electric
field, respectively. The altermagnetic exchange
manifests itself in the nonlinear constitutive
relations of the dual medium through a
magnetoelectric coupling.

At zero applied field, a stationary vortex maps
onto an electric charge with an attached quadrupole
of magnetic flux. The charge and the flux distribution
can be reversed independently by reversing the
winding and the core polarity, respectively.
For a symmetric vortex, the total magnetic flux
vanishes, leaving no net flux for a charge-flux
exchange phase~\cite{Dasgupta}. While the out-of-plane
canting gives rise to the flux quadrupole, the
in-plane canting mediates a fourfold interaction
that favors a diagonal orientation of a
vortex--antivortex pair.

The equilibrium spin current of a vortex makes
nonlinear magnetoelectric interactions accessible
through linear-response measurements. In the dual
description, the equilibrium twist supplies both
factors of the electric displacement in the quartic
interaction $-\lambda m_zs_zD_xD_y$, leaving a
bilinear coupling between the net and staggered
spins. A uniform perpendicular magnetic field
isolates this interaction and induces a quadrupolar
tilt of the N\'eel vector that decays as $1/r^2$
with distance from the vortex core.

The polarization of the acoustic waves radiated by
an oscillating vortex--antivortex pair provides a
complementary probe of the mixing of the bulk
modes. The net and staggered spins oscillate in
phase along one crystal diagonal and out of phase
by $\pi$ along the other. For a slowly translating
unit vortex, both bulk mode mixing and the local
magnetoelectric coupling contribute to the $1/r^3$
tail of the motion-induced tilt. Their contributions
can be distinguished by their angular dependence,
with the first harmonic arising entirely from the
quartic interaction.

The common microscopic origin of these two mechanisms
suggests a possible experimental test of the exchange
model. In principle, the relative amplitude and phase
of the net and staggered spin oscillations along a
crystal diagonal could be used to determine the
signed ratio $\lambda/K$ at a known wave number.
Within our model, the same ratio governs the
field-induced tilt and both angular harmonics of
a translating vortex (Table~\ref{tab:responses}).
As illustrated in Sec.~\ref{sec:harmonics},
additional interactions allowed by crystal symmetry
can modify the relative weights of these harmonics
while leaving the linear spin-wave spectrum unchanged.
Comparing these responses may thus provide insight
into microscopic exchange interactions that are
difficult to probe by linear spin-wave spectroscopy
alone.

\section*{Acknowledgments}

The author thanks Yaroslav Tserkovnyak and Daniel Loss
for past collaborations on related topics. This work was
supported by the Quantum Center at KFUPM under Grant
No.~INQC2600. 
The author developed the research project, formulated its central questions, and obtained the key results documented in the original research notes without AI assistance. OpenAI Codex (GPT-6) was subsequently used to refine the theoretical formulation and improve the presentation of the manuscript. The author takes full responsibility for the content of this work.

\section*{Data availability}
The results are analytical. Figure~\ref{fig:duality} is
schematic. Figure~\ref{fig:overview} illustrates the
angular dependences in Eqs.~\eqref{eq:h-tilt},
\eqref{eq:tail}, and \eqref{eq:polarization}.

\appendix

\section{Derivation of the nonlinear dual action}
\label{app:technical}

To obtain the nonlinear dual action in
Sec.~\ref{sec:dual-action}, we integrate over the phase
derivatives at fixed $\theta$, $\pi_\theta$, and $A_\mu$.
The Gaussian in Eq.~\eqref{eq:phase-block} determines
both the field-dependent part of the Lagrangian and
the integration measure. Completing the square gives
the following contribution to Eq.~\eqref{eq:dual},
\begin{equation}
 -\tfrac12\bar j^\mu(\mathsf Q^{-1})_{\mu\nu}\bar j^\nu
 =-\frac{b^2}{2\rho_s\sin^2\theta}
 +\tfrac12\mathbf U^{\mathsf T}\mathsf M^{-1}\mathbf U .
\end{equation}
The eigenvectors of $\mathsf M$ lie along the two
crystal diagonals $\boldsymbol\delta_\pm$. Their
eigenvalues are $\rho_s\sin^2\theta\pm(\lambda b/c)\cos\theta$,
respectively.

The temporal and spatial components of the Gaussian
contribute separately to the measure. Since
$\det\mathsf Q=\rho_s\sin^2\theta\det\mathsf M$,
integration over the temporal component supplies
a factor $1/\sin\theta$ per cell for $0<\theta<\pi$.
It cancels the angular measure $\mathcal J_\theta$.
The spatial components leave the factor
$\prod_x[\det\mathsf M(x)]^{-1/2}$ in
Eq.~\eqref{eq:dual-total}, with phases fixed by the
real-time prescription. At the poles we use regular
spin coordinates. Wherever $\mathsf M$ is singular
we retain the parent action~\eqref{eq:parent}.

\section{Effective action for the dual gauge field}
\label{app:gauge}

We derive the quadratic gauge action of
Sec.~\ref{sec:gauge-action} by eliminating first
the momentum $\pi_z$ and then the staggered tilt
$m_z$. Throughout this calculation we hold the gauge
field fixed. For small deviations from uniform
in-plane order, $\partial_{xy}\theta\simeq-\partial_{xy}m_z$
and $\pi_\theta\simeq-\pi_z$. The definition of
$\mathbf U$ just before Eq.~\eqref{eq:matrix} gives
\begin{equation}
 \mathbf U\simeq\hat{\mathbf z}\times\mathbf e+\lambda\mathcal T^\dagger\pi_z .
\end{equation}
The correction to $\mathsf M=\rho_s\mathsf I$
is quadratic in the deviations and multiplies two
factors of $\mathbf U$. It therefore first enters
the action at fourth order. In the cross term of
$\mathbf U^2$, integration by parts replaces
$(\hat{\mathbf z}\times\mathbf e)\cdot\mathcal T^\dagger\pi_z$
by $\pi_z F[\mathbf e]$ in the bulk, where
$F[\mathbf e]=\mathcal T(\hat{\mathbf z}\times\mathbf e)$.
The square of $\mathcal T^\dagger\pi_z$ similarly
gives $\pi_z\mathcal T\mathcal T^\dagger\pi_z$.
To quadratic order Eq.~\eqref{eq:dual} becomes
\begin{align}
 \mathcal L_{\rm d}^{(2)}={}&
 \frac{\mathbf e^2-b^2}{2\rho_s}
 -\frac{\rho_s}{2}(\nabla m_z)^2-\frac K2m_z^2
 -\frac{\lambda b}{c}\partial_{xy}m_z\notag\\
 &+\pi_z\left(\dot m_z+\frac{\lambda}{\rho_s}F[\mathbf e]\right)
 -\frac{1}{2\chi}\pi_z\mathcal N^{-1}\pi_z .
 \label{eq:linear-dual}
\end{align}
Using $\sigma_x^2=\mathsf I$, we have
$\mathcal T\mathcal T^\dagger=-\nabla^2/4$.
The momentum kernel is therefore
\begin{equation}
 \mathcal N^{-1}=1-\frac{\lambda^2}{c^2}\mathcal T\mathcal T^\dagger
 =1+\frac{\lambda^2}{4c^2}\nabla^2 .
 \label{eq:operators}
\end{equation}
For $\lambda^2 k^2<4c^2$ this operator is positive.
Restricting the theory to these wave numbers and
integrating over $\pi_z$ replaces the last two
terms of Eq.~\eqref{eq:linear-dual} by
\begin{equation}
 \frac{\chi}{2}\left(\dot m_z+\frac{\lambda F[\mathbf e]}{\rho_s}\right)
 \mathcal N\left(\dot m_z+\frac{\lambda F[\mathbf e]}{\rho_s}\right).
\end{equation}
After integration by parts, the terms involving
$m_z$ are $-m_z\mathcal K_m m_z/2+m_zJ_m$, with
$\mathcal K_m$ and $J_m$ given in
Eq.~\eqref{eq:tilt-source}. Completing the square
in $m_z$ adds $J_m\mathcal K_m^{-1}J_m/2$ to the
remaining terms. Restoring the vortex source gives
Eq.~\eqref{eq:gauge-action}.

To determine how the coupling to the tilt affects
the polarization of the dual photon, we compare the
longitudinal components of the electric displacement
and the electric field. In the absence of vortices,
the linearized Maxwell equations and constitutive
relations give
\begin{equation}
 \nabla\cdot\mathbf D=0,\qquad
 \nabla\cdot\mathbf e=\frac{\lambda}{2}(\partial_x^2-\partial_y^2)\pi_z .
\end{equation}
The displacement is transverse to the wave vector.
The electric field can have a longitudinal component,
but the polar momentum fixes it. For the acoustic
mode $\pi_z$ is first order in $\lambda$, so this
component appears only at second order. The dual
photon still has a single polarization. When the
two modes mix, the frequency dependence of
$\mathcal K_m^{-1}$ retains the dynamics of the
tilt in the gauge action.

Finally, we recover the electrostatic energy used
in Sec.~\ref{sec:interaction}. In the planar exterior
of a stationary vortex $b=J_m=0$. Since $F$ includes
a rotation, $F^\dagger f=-\hat{\mathbf z}\times
(\mathcal T^\dagger f)$ and
$FF^\dagger=\mathcal T\mathcal T^\dagger$.
Varying Eq.~\eqref{eq:gauge-action} with respect to
$\mathbf e$ gives
\begin{equation}
 \rho_s\mathbf D=\mathbf e+\frac{\lambda^2}{c^2}F^\dagger\mathcal N F[\mathbf e].
\end{equation}
Applying $F$ and using Eq.~\eqref{eq:operators}, we
find $\rho_s F[\mathbf D]=\mathcal N F[\mathbf e]$.
Substitution then gives
\begin{equation}
 \mathbf e=\rho_s\mathbf D-\chi\lambda^2 F^\dagger F[\mathbf D].
\end{equation}
Since $F[\mathbf D]=\mathcal T\mathbf v$,
taking the scalar product with $\mathbf D/2$ and
integrating by parts yields Eq.~\eqref{eq:electrostatic}.

\section{Vortex core energy and spin quadrupole}
\label{app:core-interaction}

The same core profile determines the energy gained
by canting and the sign of the spin quadrupole.
We evaluate both on the AFM vortex $\mathbf m_0$.
Canting changes the profile at order $\epsilon_{\rm a}^2$.
Since $\mathbf m_0$ is stationary, this change first
affects the energy at order $\epsilon_{\rm a}^4$.

We use the dimensionless radius $x=r/\xi$ throughout
this appendix. Primes here denote derivatives with
respect to $x$. For $\phi=q\beta+\phi_0$ and
$q=\pm1$, the static limit of Eq.~\eqref{eq:tilt-closure}
at $\lambda=0$ gives
\begin{equation}
 (x\theta')'=\tfrac12 x\sin(2\theta)(x^{-2}-1).
 \label{eq:radial}
\end{equation}
For positive polarity $\theta(0)=0$ and $\theta(\infty)=\pi/2$. Reversing the polarity takes $\theta$ to $\pi-\theta$.

Only the part of $\partial_{xy}\mathbf m$ transverse
to $\mathbf m$ contributes to the canting energy.
Writing its two projections [Eq.~\eqref{eq:projections}]
as $\xi^2T_\theta=f\sin2\beta$ and
$\xi^2T_\phi=qg\cos2\beta$, we use Eq.~\eqref{eq:radial}
to eliminate $\theta''$ and obtain
\begin{align}
 f&=\frac{\sin(2\theta)}{2}\left(\frac1{x^2}-\frac12\right)
       -\frac{\theta'}x,\\
 g&=\frac{\theta'\cos\theta}{x}-\frac{\sin\theta}{x^2}.
\end{align}
Since $(\mathbf m\times\partial_{xy}\mathbf m)^2
=T_\theta^2+T_\phi^2$, the two harmonics enter
the angular integral with equal weight. Equation~\eqref{eq:static}
then yields $\delta\mu_{\rm cl}/\rho_s
=-C_{\rm c}\epsilon_{\rm a}^2/2$ to leading order, with
\begin{equation}
 C_{\rm c}=\pi\int_0^\infty x\,dx\,(f^2+g^2).
 \label{eq:core-integral}
\end{equation}

The energy depends on the squares of both projections.
The hard-axis spin density singles out the sign of
$f$, since
\begin{equation}
 s_z=\frac{\chi\lambda}{\xi^2}\sin\theta\, f\sin2\beta .
\end{equation}
To determine which diagonal carries positive spin,
consider the positive-polarity profile with
$0<\theta<\pi/2$ for $x>0$. By Eq.~\eqref{eq:radial},
$x\theta'$ increases up to $x=1$ and then decreases
to zero. Thus $\theta'>0$ and the expression for $f$
gives $f<0$ for $x\ge\sqrt2$. Near the origin, writing
$u=\theta'(0)$, we obtain
\begin{align}
 \theta&=ux-(u/8+u^3/12)x^3+O(x^5),\\
 f&=-u(1/4+u^2/2)x+O(x^3).
\end{align}
The function $f$ therefore starts out negative.
At a first zero in $0<x<\sqrt2$ we would need
$f'\ge0$. Differentiating $f$ and using
Eq.~\eqref{eq:radial} at such a zero gives
\begin{equation}
 x^3 f'=-\tfrac12\sin(2\theta)
 \big[1-(1-x^2/2)^2\cos(2\theta)\big]<0 .
\end{equation}
Hence $f<0$ for all $x>0$. For $p=+1$ and $\lambda>0$
the spin density is therefore positive along
$\boldsymbol\delta_-$ and negative along
$\boldsymbol\delta_+$. Reversing the polarity changes
the sign of $f$ and leaves $g$ unchanged.

Near the origin both $f$ and $g$ vanish linearly.
At large $x$, $f$ decays exponentially while
$g\simeq-1/x^2$. The integral in
Eq.~\eqref{eq:core-integral} is therefore finite,
strictly positive, and independent of the signs of
the polarity and winding.

\addtocontents{toc}{\protect\referencesintoc}
\renewcommand{\bibpreamble}{%
  \interlinepenalty=10000\raggedright
  \rightskip=7pt plus 1fil 
}
%

\end{document}